\documentclass[aip,jcp,reprint,floatfix,amsmath,amssymb,superscriptaddress]{revtex4-2}
\usepackage{graphicx}
\usepackage{bm}
\usepackage[T1]{fontenc}
\usepackage{newtxtext,newtxmath}
\usepackage[colorlinks=true,linkcolor=blue!50!black,citecolor=blue!50!black,urlcolor=blue!50!black]{hyperref}
\input{si_labels}
\newcommand{\app}{a''}
\newcommand{\knr}{k_\mathrm{NR}}
\newcommand{\kr}{k_\mathrm{R}}
\graphicspath{{figures/}}
\AddToHookNext{shipout/foreground}{%
 \put(\dimexpr 1in+\hoffset+\oddsidemargin\relax,
      -\dimexpr 1in+\voffset+\topmargin+\headheight+\headsep+\textheight+20pt\relax){%
  \begin{minipage}[t]{\textwidth}\footnotesize\raggedright\urlstyle{rm}
  This manuscript has been submitted to The Journal of Chemical Physics. Following publication, it will be available at \url{https://pubs.aip.org/aip/jcp}.\par
  \copyright~2026 The authors. This preprint is distributed under the Creative Commons Attribution-NonCommercial 4.0 International License (\url{https://creativecommons.org/licenses/by-nc/4.0/}).
  \end{minipage}}}

\begin{document}

\title{The hydrogen--deuterium isotope effect in the silicon T center:\texorpdfstring{\\}{ }Microscopic mechanisms from first principles}

\newcommand{\McGillAffil}{Department of Physics, McGill University, Montr\'eal, QC H3A 2T8, Canada}
\newcommand{\NanoAffil}{Nanoacademic Technologies Inc., Montr\'eal, QC H3A 1E7, Canada}

\author{Nathaniel M.\ Vegh}
\email[Author to whom correspondence should be addressed: ]{nathaniel.vegh@mail.mcgill.ca}
\affiliation{\McGillAffil}
\affiliation{\NanoAffil}
\author{Zhanghao Zhouyin}
\affiliation{\McGillAffil}
\author{Hong Guo}
\affiliation{\McGillAffil}

\date{20 December 2026}

\begin{abstract}
The T center, a light-emitting defect in silicon formed by two carbon atoms and one hydrogen atom, is a promising spin--photon interface for quantum communication. Recent experiments have shown that replacing its hydrogen with deuterium lengthens the excited-state lifetime 5.4-fold. From first-principles calculations we obtain lifetimes of 0.890~$\mu$s for hydrogen and 4.504~$\mu$s for deuterium at 4.2~K, compared with experimentally measured values of 0.885 and 4.807~$\mu$s. We find that deuteration slows nonradiative decay by a factor of 20.6 while increasing the radiative rate by only 1.25\%. We combine a six-band description of the bound hole with six coupled local vibrations and the surrounding silicon lattice. The C--D stretch takes up less energy than the C--H stretch, so more lattice phonons must be emitted in a single transition. The first stretch overtone and its combinations with two bends account for 47\% of the decrease in nonradiative decay. With linear electron--phonon coupling, the ratio of the deuterium lifetime to the hydrogen lifetime is only 1.46, even for anharmonic vibrations. Including nonlinear coupling raises this ratio to 5.06, close to the experimental value of 5.43. Anharmonic vibrations alone are therefore not sufficient. Nonlinear electron--phonon coupling is responsible for most of the isotope effect. At zero stress, we calculate photon yields of 15\% for hydrogen and 79\% for deuterium. For deuterated centers under a uniaxial stress of 0.20~GPa perpendicular to the mirror plane, we predict yields of 50\% in compression and 83\% in tension.
\end{abstract}

\maketitle

\section{Introduction}\label{sec:intro}
A silicon T center can store information in an electron spin and emit a photon at the telecommunications wavelength of 1326~nm.\cite{bergeron2020,higginbottom2022} Single centers have already been integrated into silicon photonic devices.\cite{deabreu2023,johnston2024,islam2024,afzal2024,sandholzer2026} For a quantum network, a central question is how often an excitation produces a photon.

\begin{figure*}[t]
\centering
\includegraphics[width=\textwidth]{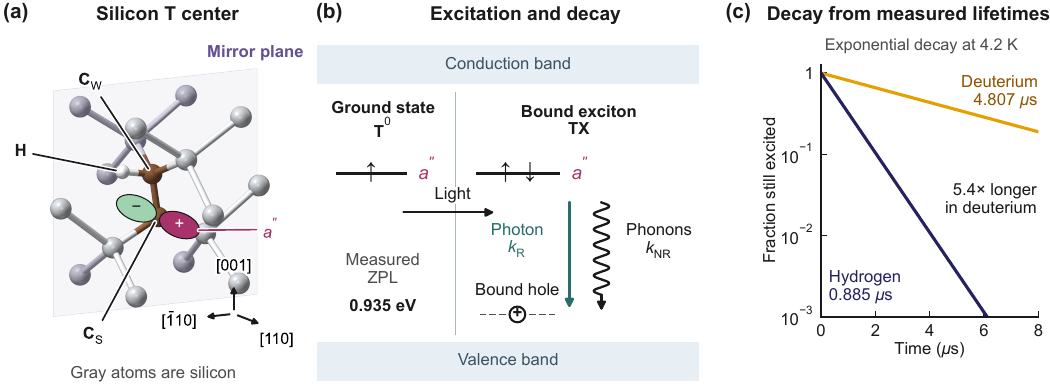}
\caption{Structure and decay of the silicon T center. (a) C$_{\rm W}$ binds hydrogen. The lobes on C$_{\rm S}$ show opposite signs of the defect orbital $\app$ across the shaded mirror plane. (b) Excitation adds a second electron to $\app$ and leaves a bound hole. Arrows on the orbital denote spins. The exciton emits light at rate $\kr$ or decays without light at rate $\knr$. The energy shown is the measured zero-phonon line (ZPL) energy.\cite{bergeron2020} (c) Exponential decays reconstructed from measured lifetimes.\cite{kazemi2026}}
\label{fig:system}
\end{figure*}

Two carbon atoms share a single silicon site in the T center. One binds a hydrogen atom [Fig.~\ref{fig:system}(a)].\cite{safonov1996} Light promotes a valence electron into an orbital localized on the other carbon. The positive charge left behind, the hole, remains bound to the defect. This electron--hole pair is the bound exciton. When the electron fills the hole, the pair can emit a photon or transfer all its energy to vibrations [Fig.~\ref{fig:system}(b)].

Kazemi \textit{et al.}\ found that replacing hydrogen (H) with deuterium (D) lengthens the lifetime from 0.885 to 4.807~$\mu$s [Fig.~\ref{fig:system}(c)].\cite{kazemi2026} Does the longer lifetime mean that more excitations produce light? For one emitting state with radiative rate $\kr$ and nonradiative rate $\knr$, the lifetime $\tau$ and photon yield $\Phi$ obey
\begin{equation}
 \frac{1}{\tau}=\kr+\knr,\qquad
 \Phi=\frac{\kr}{\kr+\knr}=\kr\tau .
 \label{eq:tau}
\end{equation}
The photon yield, or internal quantum efficiency, is the probability of emitting a photon per excitation. Slower photon emission lengthens the lifetime and reduces the yield. Slower nonradiative decay lengthens the lifetime and increases the yield.

Changing one nuclear mass affects the rates through the vibrations. To absorb the measured excitation energy of 0.935~eV, the silicon lattice must take up many vibrational quanta (phonons) in one transition.\cite{huang1950,kubo1955,englman1970} A high-frequency C--H stretch can absorb much of this energy, as in the quenching of molecular luminescence.\cite{siebrand1967,horrocks1979} Kazemi \textit{et al.}\ measured stretch energies of 333~meV for C--H and 245~meV for C--D. Treating the stretch as the only vibration that absorbs the energy, they inferred that about 98\% of excitations in D produce a photon.\cite{kazemi2026} How much nonradiative decay remains when several vibrations share the energy?

First-principles treatments of carrier capture describe motion along a single configuration coordinate,\cite{alkauskas2014} anharmonic relaxation along that coordinate\cite{kim2019} and energy sharing among many modes.\cite{nichols2025} For the T center, Dhaliah \textit{et al.}\ calculated the radiative lifetime of the bound exciton,\cite{dhaliah2022} and Turiansky \textit{et al.}\ resolved the contributions of local and bulk vibrations to the luminescence spectrum.\cite{turiansky2026} In nonradiative decay the vibrations must also absorb the energy that a photon would carry away.

Here we use first-principles calculations and a six-band model of the bound hole to obtain both decay rates. We identify the local vibrations that absorb the excitation energy and count the phonons emitted in each transition. Keeping the vibrational states fixed lets us isolate the effect of nonlinear electron--phonon coupling. We then predict how temperature and stress affect photon emission.

\section{From the bound exciton to the lifetime}\label{sec:theory}

The decay rates depend on the energy released, the vibrations that can absorb it and the overlap of the electron and hole. We first define the electronic states and the two decay rates (Sec.~\ref{sec:states}). Since much of the nonradiative decay populates excited C--H stretch levels, we treat the local vibrations anharmonically and allow the surrounding lattice to absorb the remaining energy (Sec.~\ref{sec:combined}). The bound hole extends well beyond the supercell, requiring a separate description matched to density functional theory near the defect (Sec.~\ref{sec:hole}). We then determine how atomic motion couples the electronic states (Sec.~\ref{sec:rate}) and combine the two exciton doublets to obtain the lifetime and photon yield (Sec.~\ref{sec:exchange}). Table~\ref{tab:workflow} summarizes the electronic structure calculations.

\begin{table*}[t]
\caption{Electronic structure calculations used to predict the lifetime. Atom counts refer to periodic supercells or to the Si neighbors in hydrogen-terminated clusters. A separate 1730-atom harmonic calculation gives the static effect of lattice zero-point motion on the local potential (Supplementary Sec.~\textcolor{black}{\ref*{S-sec:coordinates}}).}
\label{tab:workflow}
\begin{ruledtabular}
\begin{tabular}{llll}
Quantity & Code & Method & System\\\hline
Relaxed excitation energy, local forces and electron density & VASP & HSE06 & 218 atoms\\
Si lattice force constants & VASP & PBE & 218 atoms, 216 in pure Si\\
Local vibrations and bond energies & RESCU & PBE & 66 atoms\\
Correlation correction to bond energies & Psi4 & CCSD(T), MP2 & Cluster with 4 Si atoms\\
Effect of the second shell on the correction & Psi4 & MP2, PBE & Cluster with 16 Si atoms\\
Valence states for the six-band hole Hamiltonian & RESCU & HSE06 & 218 atoms, 216 in pure Si\\
Linear electron--phonon couplings and transition current & VASP & HSE06 & 218 atoms\\
Change in coupling as the bond deforms & RESCU & HSE06 & 66 atoms\\
Response of neighboring atoms & VASP & PBE & 218 atoms\\
Size dependence of couplings and transition current & VASP & PBE & 218 and 514 atoms\\
Independent test of three in-plane displacements & RESCU & PBE & 514 and 1002 atoms
\end{tabular}
\end{ruledtabular}
\end{table*}

\subsection{Electronic states and decay rates}\label{sec:states}

The T center has one mirror plane,\cite{safonov1996} and we choose [110] as its normal. Reflection leaves an even orbital or displacement unchanged and reverses the sign of an odd one. As a result, this symmetry determines which motions can drive recombination.

In the ground state T$^0$, an unpaired electron occupies the odd orbital $\app$ on C$_{\rm S}$ [Fig.~\ref{fig:system}(a)], while C$_{\rm W}$ binds H. The subscripts denote strong and weak $^{13}$C hyperfine coupling to the electron, respectively.\cite{kazemi2026} In the bound exciton TX, two electrons occupy $\app$ and the resulting negative center binds the hole. The local crystal field and spin--orbit interaction split the lowest hole states into two pairs, TX0 and TX1. Each pair forms a Kramers doublet whose members are related by time reversal and have equal energy at zero magnetic field.\cite{bergeron2020,clear2024}

For each member of a doublet we fix the electronic basis as the nuclei move (the crude adiabatic approximation). In the basis of T$^0$ and TX the Hamiltonian is
\begin{equation}
 \hat H=\hat T_{\rm nuc} I_2+
 \begin{pmatrix}
 V_{\rm g}(\bm q)&W(\bm q)\\
 W^*(\bm q)&V_{\rm e}(\bm q)
 \end{pmatrix},
 \label{eq:vibronic}
\end{equation}
where $\bm q$ denotes atomic displacements and $\hat T_{\rm nuc}$ the nuclear kinetic energy. Here $I_m$ is the $m$-dimensional identity. The diagonal potentials $V_{\rm g}$ and $V_{\rm e}$ determine the vibrations of T$^0$ and TX, while the off-diagonal matrix element $W$ lets the electron fill the hole without emitting light. Anharmonicity in the potentials changes the vibrational energies and wavefunctions, whereas higher-order vibronic couplings in $W$ change the amplitude for reaching each final state.

We first solve for the vibrations on each potential surface. For doublet $s=0,1$, the energy between the two vibrational ground states is the zero-phonon line (ZPL) energy $L_s$. Decay from the lowest vibrational state $i$ of that doublet leaves T$^0$ in state $f$ with vibrational excitation energy $\varepsilon_f$. We calculate the transition amplitudes to first order. Fermi's golden rule then gives the nonradiative rate $a_s$ and photon emission rate $p_s$,\cite{huang1950,kubo1955,alkauskas2014}
\begin{align}
 a_s&=\frac{2\pi}{\hbar}\sum_f|\langle f|W|i\rangle|^2 G_\eta(L_s-\varepsilon_f),\label{eq:nr}\\
 p_s&=\frac{n_r}{3\pi\epsilon_0\hbar^4c^3}
 \sum_{\varepsilon_f<L_s}(L_s-\varepsilon_f)^3
 |\langle f|\bm\mu|i\rangle|^2 .\label{eq:light}
\end{align}
In Eq.~\eqref{eq:nr} vibrations absorb all of $L_s$, and a unit-area Gaussian $G_\eta$ of standard deviation $\eta$ smooths the discrete spectrum. A promoting mode mixes the electronic states through $W$, whereas an accepting mode takes up energy. A single vibration can do both.

In Eq.~\eqref{eq:light}, by contrast, a photon carries the remaining energy $L_s-\varepsilon_f$. The transition dipole $\bm\mu$ includes the electron charge, and $n_r=3.48$ is the refractive index of Si. Both rates include a sum over spin and an average over the two members of the doublet.

\emph{Electronic structure.} We use density functional theory (DFT) in VASP\cite{kresse1996} for energies, forces and local transition amplitudes. To determine how the defect binds the hole, we use RESCU\cite{rescu2016} to project the valence states of pristine and defective cells onto a common set of silicon orbitals (Sec.~\ref{sec:hole}). The range of the force constants sets the supercell size. We displace atoms within 6.5~\AA\ of the carbon midpoint and include bulk Si force constants out to 7~\AA. The smallest cubic supercell whose half-width exceeds both distances contains $3\times3\times3$ conventional Si cells (half-width 8.20~\AA). Replacing one Si by C$_2$H gives 218 atoms (Supplementary Sec.~\textcolor{black}{\ref*{S-sec:cell}}). We treat the more extended hole separately.

We use the Perdew--Burke--Ernzerhof (PBE) functional\cite{pbe1996} for the Si lattice and the HSE06 hybrid functional\cite{heyd2003,krukau2006} for the excitation energy and local force constants. To combine the two sets of force constants, we use the same PBE lattice constant of 5.469~\AA\ throughout the VASP calculations. In this 16.407~\AA\ supercell we use a 400~eV plane-wave cutoff and $\Gamma$-point sampling. For TX we promote a spin-down electron from the highest occupied valence orbital to $\app$ and hold this occupation fixed as the density relaxes ($\Delta$SCF). Relaxing the ions separately for T$^0$ and TX gives an HSE06 gap of 897.63~meV before the zero-point correction (Supplementary Secs.~\textcolor{black}{\ref*{S-sec:cell}} and \textcolor{black}{\ref*{S-sec:updatedGap}}).

\begin{figure*}[t]
\centering
\includegraphics[width=\textwidth]{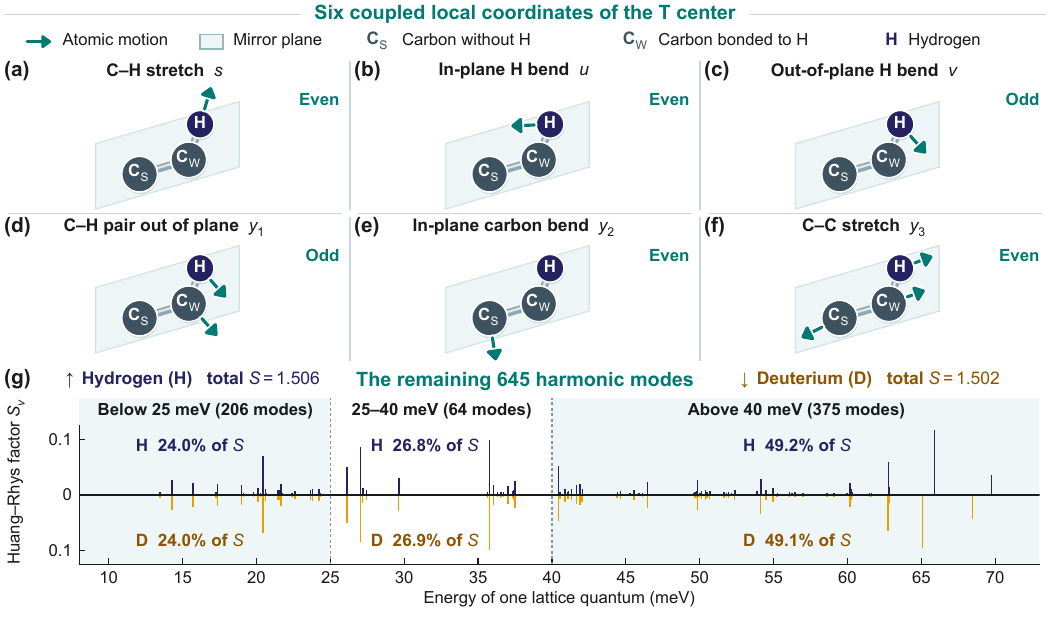}
\caption{Local and lattice vibrations of the T center. (a)--(f) Arrows show the six local motions, scaled separately in each panel. Reflection in the shaded plane preserves even motions and reverses odd ones. (g) Each line gives the Huang--Rhys factor $S_\nu$ of a lattice mode, plotted upward for H and downward for D. All factors are positive. Percentages give the share of $S=\sum_\nu S_\nu$ in each energy range.}
\label{fig:motion}
\end{figure*}

\subsection{Vibrations of the defect and the lattice}\label{sec:combined}

Nonradiative decay must deposit the full ZPL energy into vibrations. We therefore need the vibrational levels of the defect and of the surrounding lattice in both T$^0$ and TX. We start from the force constants, which describe how moving one atom changes the force on another. In both T$^0$ and TX we displace H and the two carbons individually by $\pm0.030$~\AA\ along each Cartesian axis. These 36 HSE06 calculations give the forces on all 218 atoms and hence the force constants involving C$_2$H.

The Si--Si force constants, in contrast, require displacing the Si atoms themselves. To limit the cost, we use PBE near the defect and bulk PBE force constants farther away. We also assume that after C$_2$H relaxes, the effective Si--Si force constants are the same in both states. We then combine this common lattice response with the HSE06 force constants for each state (Supplementary Sec.~\textcolor{black}{\ref*{S-sec:cell}}).

We describe the local vibrations by six coordinates, each measuring the amplitude of one motion [Fig.~\ref{fig:motion}(a)--(f)]. The first three describe the C--H stretch and the in-plane and out-of-plane bends. The other three describe motion of the C--H pair out of the mirror plane, in-plane bending of the carbon pair and stretching of the C--C bond. Successive excitations of the C--H stretch require progressively less energy. To capture this anharmonicity and the mixing of these motions, we solve the vibrational Schr\"odinger equation in all six coordinates simultaneously. We write the potential of each state as
\begin{equation}
 V(\bm b,\bm y)=V_{\rm CH}(\bm b)+\bm g(\bm b)^T\bm y
 +\tfrac12\bm y^T\kappa(s)\bm y+V_{\rm CC}(q_c).
 \label{eq:local}
\end{equation}
Here $\bm b=(s,u,v)$ gives the displacement of H relative to C$_{\rm W}$ along the bond and along the two bends, and $\bm y$ contains the three carbon coordinates. The first term is the potential of the C--H bond. The second and third terms describe how moving H changes the forces and the force constants of the carbon motions. The last term adds the anharmonicity of the C--C bond, whose length changes by $q_c$. The relaxed geometry and force constants fix the minimum and curvature of each potential, and opposite H displacements also constrain cubic terms in the TX potential (Supplementary Sec.~\textcolor{black}{\ref*{S-sec:coordinates}}).

The stretch overtone and its combinations with the bends sample C--H displacements far from the minimum, so $V_{\rm CH}$ must remain accurate there. We first calculate PBE energies in the 66-atom supercell with only H displaced. We fit an extended Morse potential along the bond and polynomial terms for the bends and for stretch--bend coupling. We then refine this potential with a local correction for electron correlation. For this correction we cut two finite clusters from the relaxed supercell. The small cluster contains C$_2$H and its four Si neighbors, and the large cluster also includes the 12 Si atoms in the second shell. We terminate the dangling Si bonds with hydrogen and move only the H bonded to carbon, to the same 31 positions in both clusters. In Psi4\cite{smith2020psi} we use coupled-cluster theory [CCSD(T)]\cite{raghavachari1989} for the small cluster and second-order perturbation theory (MP2)\cite{moller1934} to estimate the contribution of the second shell. With all energies measured from the undisplaced geometry, the correction is
\begin{equation}
 \delta V(\bm b)=E^{\rm small}_{\rm CCSD(T)}
 +\big(E^{\rm large}_{\rm MP2}-E^{\rm small}_{\rm MP2}\big)-E^{\rm large}_{\rm PBE}.
 \label{eq:correction}
\end{equation}
The first term is the coupled-cluster energy of the small cluster. The bracket adds the effect of the second shell. The last term subtracts the PBE energy of the large cluster, so that the correction replaces the PBE description of the local bond instead of adding to it. A 13-term fit reproduces $\delta V$ with a root-mean-square residual of 4.31~meV and uses no measured vibrational energies. We add the same ground-state correction to $V_{\rm CH}$ in both T$^0$ and TX. The underlying electronic potential energy surfaces are common to all isotopes, with isotope dependence entering through the nuclear masses.

Removing three translations and six local coordinates leaves $3\times218-3-6=645$ harmonic lattice modes, whose frequencies and directions can change on excitation. We include the static effect of lattice zero-point motion on the local potential (Table~\ref{tab:workflow}) and neglect dynamical coupling between local and lattice vibrations.

To quantify the shift in equilibrium geometry on excitation, we project it onto each ground-state mode $\nu$. Its mass-weighted displacement $\Delta Q_\nu$ and angular frequency $\omega_\nu$ give the Huang--Rhys factor
\begin{equation}
 S_\nu=\frac{\omega_\nu}{2\hbar}(\Delta Q_\nu)^2 .
\end{equation}
The Huang--Rhys factors are nearly identical in H and D [Fig.~\ref{fig:motion}(g)]. The 25--40~meV interval groups the peaks near 27 and 36~meV. Its 64 modes account for 27\% of $S=\sum_\nu S_\nu$ in each isotope. We use all 645 individual modes in the rate calculation.

Adding the change in zero-point energy to the relaxed gap gives the TX0 ZPL energy. For H we obtain $897.63-2.81=894.82$~meV. For D the correction is $-2.03$~meV, giving 895.60~meV. TX1 has the same vibrational potentials and a ZPL higher by the doublet splitting.

\begin{figure*}[t]
\centering
\includegraphics[width=\textwidth]{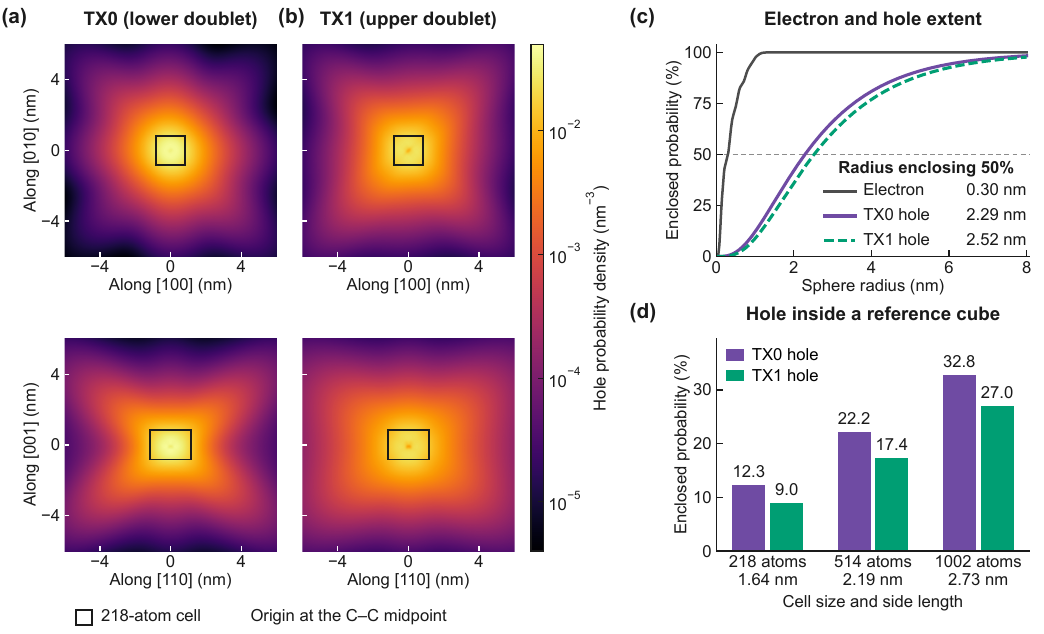}
\caption{Spatial extent of the bound hole. (a),(b) Sections through the carbon midpoint show the isolated TX0 and TX1 hole densities on a common logarithmic scale. Black outlines mark the 218-atom cell. (c) Each curve gives the probability inside a sphere. Its intersection with the dashed line gives the radius enclosing half the probability. (d) The same isolated hole integrated over three cubes centered on the defect. Even the 1002-atom cube encloses only one third of the TX0 probability.}
\label{fig:extent}
\end{figure*}

\subsection{The hole near the localized electron}\label{sec:hole}

Both decay rates depend on how much of the hole lies near the localized electron, so we need the hole wavefunction at the defect. Half the electron probability lies within 0.30~nm of the carbon midpoint, whereas the hole extends beyond the cell [Fig.~\ref{fig:extent}]. We therefore describe the hole with a separate model. At each point it has three $p$-like valence orbital amplitudes for each of two spins. We solve for all six components with the Luttinger--Kohn Hamiltonian\cite{luttinger1955,dietl2001}
\begin{align}
 H_\infty={}&\mathcal K\otimes I_2+
 \frac{\Delta_{\rm so}}{3}(I_6-\mathbf L\cdot\boldsymbol\sigma)\notag\\
 &-c_{\rm Si}I_6\int\frac{w(\mathbf r')}{|\mathbf r-\mathbf r'|}\,d^3r'
 +w(\mathbf r)\,U_\infty\otimes I_2 .
 \label{eq:isolated}
\end{align}
The first line describes motion in bulk silicon. The kinetic matrix $\mathcal K$ acts on the three orbitals, whose angular momentum $\mathbf L$ couples to spin through the Pauli matrices $\boldsymbol\sigma$ with $\Delta_{\rm so}=44$~meV. The second line adds the attraction to the normalized electron density $w$ and a short-range interaction $U_\infty$ at the defect. Silicon screens the attraction with $c_{\rm Si}=e^2/(4\pi\epsilon_0\epsilon_r)$ and $\epsilon_r=11.7$.

To estimate $U_\infty$ we compare the three valence states of the negative center with those of pure Si. We use HSE06 in RESCU at the experimental Si lattice constant of 5.431~\AA\ for a common bulk band reference.\cite{codata2022} We align the potentials far from the defect, remove the long-range electrostatic shift and assign the residual orbital shifts to $U_\infty$ (Supplementary Sec.~\textcolor{black}{\ref*{S-sec:updatedHole}}).

The hole binds by 34.99~meV in TX0 and 31.94~meV in TX1. Only the difference, 3.05~meV, enters the ZPL energies because $\Delta$SCF already includes the attraction in TX0. The radii enclosing half the hole probability are 2.29 and 2.52~nm. A cube the size of our 218-atom cell encloses only 12.3\% and 9.0\%, respectively.

Recombination depends on the hole amplitude near the electron. We weight each amplitude by the spherically averaged electron density and integrate before taking the squared modulus. Summing over orbitals and spin and averaging over the Kramers pair gives the squared hole amplitude at the defect (Table~\ref{tab:doublets}). The orbital perpendicular to the mirror plane is odd under reflection. The two in-plane orbitals are even.

\emph{Matching periodic and isolated holes.} Periodic DFT normalizes the hole in one cell and can change its orbital mixture. To match collinear DFT, we solve the periodic hole equation for three orbitals without spin--orbit coupling. The neutral reference uses the potential of T$^0$. The negative reference uses T$^-$, with a second electron in $\app$ and no bound hole.

We next determine the combination of periodic states that reproduces the isolated hole near the electron. Each column of $T$ gives the three local amplitudes of one periodic state. For one spin of the isolated hole we multiply the corresponding amplitudes by the square root of the 66-atom reference volume to obtain the dimensionless vector $\bm f$. We solve for the coefficients $\bm c$ and combine the periodic transition amplitudes in the row $\bm m$,
\begin{equation}
 T\bm c=\bm f,\qquad
 {\cal M}=\bm m\bm c=\bm mT^{-1}\bm f .
 \label{eq:matching}
\end{equation}
The first equation matches the orbital mixtures and normalizations. The second gives the transition amplitude $\mathcal M$ for the isolated center. It assumes that each local orbital has the same electronic response in both systems.

We compare PBE amplitudes in 218- and 514-atom cells after multiplying by the square root of the cell volume. The neutral reference better reproduces the change in electron--phonon coupling and the negative reference the change in transition current. Both use the same isolated hole (Supplementary Secs.~\textcolor{black}{\ref*{S-sec:revTransfer}} and \textcolor{black}{\ref*{S-sec:updatedSize}}).

\subsection{How the electron fills the hole}\label{sec:rate}

We calculate $\bm m$ by placing the hole in each of the three highest valence orbitals in turn. We use a common set of excited-state orbitals and remove the overlap of each configuration with the ground state. For each orbital $j$ we first calculate the coupling to motion in the periodic cell,
\begin{align}
 W_j(\bm q)={}&\bm q^T\widetilde D_j+B_j(\bm b)\notag\\
 &+\sum_\nu \xi_\nu C_{\nu j}(\bm b)
 +P_j\big(\bm r/(0.30~\text{\AA})\big).
 \label{eq:field}
\end{align}
The coefficients $\widetilde D_j$ describe the linear response to atomic displacements. The C--H stretch and bends $\bm b$ give the nonlinear term $B_j$. Stretching the bond also changes the couplings to neighboring motions $\xi_\nu$ by $C_{\nu j}$. The last term $P_j$ refines the response to displacement $\bm r$ of H alone and includes both linear and higher-order terms.

\emph{Linear electron--phonon coupling.} The derivative of $W_j$ with respect to a displacement gives the linear coupling for that motion. The derivative depends on the reference geometry. We use the PBE ground-state structure. For the nine H and carbon components of $\widetilde D_j$ we move each atom by $\pm0.030$~\AA\ along each axis in the 218-atom cell. We align the occupied HSE06 orbitals of both spins with the reference orbitals. A central difference gives the derivative of the ground-state Slater determinant. We project it onto each excited configuration and multiply by the negative of the vertical gap (0.965~eV at this fixed geometry). The relaxed gap corrected for zero-point motion sets $L_0$.

\emph{Nonlinear electron--phonon coupling.} The coupling also changes when the bond is already stretched or bent. We use HSE06 in RESCU at 20 H positions on the bond axis and 19 off it in a 66-atom cell. At each position we move H a further $\pm0.020$~\AA\ along the stretch and each bend. We estimate the derivatives at these geometries from single-particle orbitals. We take a central difference of the overlap between the displaced defect orbital and each initial valence orbital, then multiply by their energy separation. We track orbital phases to preserve relative signs and fit the derivatives of a smooth function to these values. Removing its constant and linear terms leaves $B_j$.

We also shorten the bond by 0.15~\AA\ or lengthen it by 0.15, 0.30 or 0.45~\AA. At each length we use PBE in the 218-atom cell to calculate the couplings for both carbons and 17 nearby Si atoms. If stretching by $s$ changes the coupling to a neighboring displacement $y$ by $\beta s$, the two motions contribute $\beta sy$ to $W_j$. For $P_j$ we displace H along both bends simultaneously in the 66-atom cell and use eight HSE06 displacements along the bond in the 218-atom cell (Supplementary Sec.~\textcolor{black}{\ref*{S-sec:nonlinear}}).

To account for cell size, we compare the nine PBE coupling coefficients for each orbital in 514- and 218-atom cells. We multiply $W_j$ by the ratio of their volume-normalized vector lengths, assuming the same scaling at every order (Supplementary Sec.~\textcolor{black}{\ref*{S-sec:nonlinear}}). These three amplitudes form $\bm m$ in Eq.~\eqref{eq:matching}, which gives $W$ for the isolated hole.

\emph{Coupling to light.} We calculate the transition current between the same states, including the contribution near the nuclei with the projector augmented-wave method.\cite{blochl1994} Moving H by $\pm0.150$~\AA\ along the bond and $\pm0.030$~\AA\ along each bend gives the linear and quadratic changes in current. We convert the current to a dipole by expanding about the vertical gap through fourth order (Supplementary Sec.~\textcolor{black}{\ref*{S-sec:light}}).

\emph{Summing the transitions.} Motions reaching the same final state can interfere, so we add their amplitudes before squaring. We retain $n=14$ functions per bond coordinate and local levels through 1.190~eV. A time correlation function sums over all 645 lattice modes. For nonradiative decay we use $\eta=5$~meV and test widths down to 2~meV (Supplementary Sec.~\textcolor{black}{\ref*{S-sec:updatedTests}}).

\subsection{Lifetime and photon yield}\label{sec:exchange}

The exciton can absorb an acoustic phonon to reach TX1 or emit one to return to TX0. We calculate transfer rates from the phonon strain at the doublet splitting and the deformation potentials of Si.\cite{bir1974,piot2022} At 4.2~K the populations redistribute in 2.76~ps, leaving 0.022\% in TX1.

Let $u$ and $d$ be the upward and downward transfer rates and $k_s=p_s+a_s$ the decay rate of doublet $s$. The populations $\bm n=(n_0,n_1)^T$ obey
\begin{equation}
 \dot{\bm n}=-K\bm n,\qquad
 K=\begin{pmatrix}k_0+u&-d\\-u&k_1+d\end{pmatrix}.
 \label{eq:populations}
\end{equation}
We calculate all rates in $K$ without fitting either lifetime. Both populations then decay with inverse lifetime $1/\tau$ given by the smaller eigenvalue of $K$. Their relative populations during this slow decay weight the rates in Table~\ref{tab:doublets} to give $\kr$ and $\knr$ in Table~\ref{tab:five}. For the yield we integrate the photon flux $p_0n_0+p_1n_1$ from excitation of TX0 through the initial redistribution and subsequent decay (Supplementary Sec.~\textcolor{black}{\ref*{S-sec:revKinetics}}).

\begin{table}[!tbp]
\caption{Exciton doublets at 4.2~K before population transfer. Rates are in $10^3$~s$^{-1}$. Each percentage gives the contribution of the odd orbital to the quantity directly above it. Extra digits here and in Table~\ref{tab:five} allow numerical comparison.}
\label{tab:doublets}
\begin{ruledtabular}
\begin{tabular}{lrr}
Quantity & TX0 & TX1\\\hline
Hole binding energy (meV) & 34.99 & 31.94\\
Squared hole amplitude ($10^{-5}$~\AA$^{-3}$) & 3.628 & 1.887\\
\quad Contribution of odd orbital (\%) & 3.19 & 44.53\\\hline
\multicolumn{3}{l}{\textit{Hydrogen}}\\
ZPL energy (meV) & 894.819 & 897.872\\
Radiative rate & 173.74 & 125.53\\
Nonradiative rate & 949.88 & 2659.21\\
\quad Contribution of odd orbital (\%) & 37.1 & 93.4\\\hline
\multicolumn{3}{l}{\textit{Deuterium}}\\
ZPL energy (meV) & 895.597 & 898.649\\
Radiative rate & 175.92 & 126.83\\
Nonradiative rate & 46.07 & 157.08\\
\quad Contribution of odd orbital (\%) & 46.8 & 93.4\\
\end{tabular}
\end{ruledtabular}
\end{table}

\begin{figure*}[t]
\centering
\includegraphics[width=\textwidth]{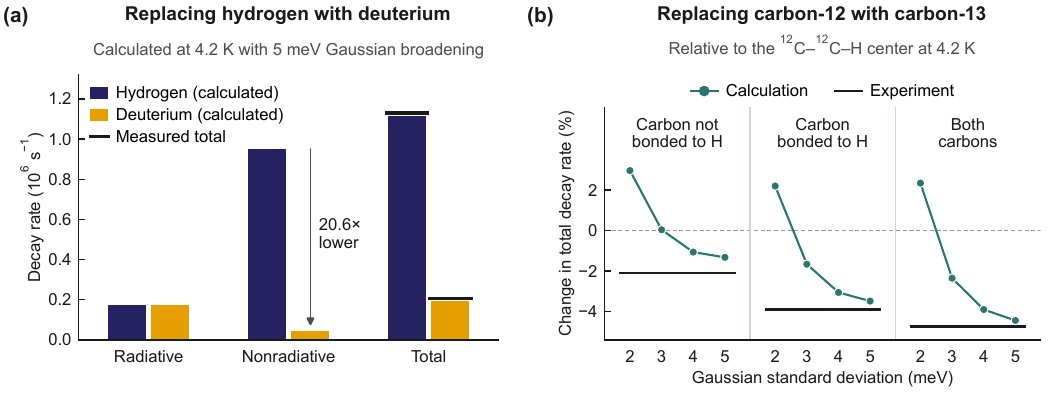}
\caption{Isotope effects at 4.2~K. Black lines give rates or rate changes from measured lifetimes.\cite{kazemi2026} (a) At a Gaussian width of 5~meV, deuteration slows nonradiative decay by a factor of 20.6 while barely changing photon emission. (b) Each point compares a $^{13}$C variant with $^{12}$C$_2$H at the same width. Lines join the four widths for each composition. Above the dashed line substitution speeds up decay. All three changes reverse sign between 2 and 5~meV.}
\label{fig:isotopes}
\end{figure*}

\begin{table*}[t]
\caption{Decay rates, photon yields and lifetimes at 4.2~K. Calculations use the predicted TX0 ZPL energy and doublet splitting. The yield is the probability of photon emission after excitation of TX0. The last column gives measured lifetimes.\cite{kazemi2026} All three $^{13}$C variants retain hydrogen.}
\label{tab:five}
\begin{ruledtabular}
\begin{tabular}{lrrrrrr}
 & \multicolumn{5}{c}{Calculation} & Experiment\\
\cline{2-6}\cline{7-7}
Center & TX0 ZPL & Radiative rate & Nonradiative rate & Photon yield & Lifetime & Lifetime\\
 & (meV) & \multicolumn{2}{c}{($10^3$~s$^{-1}$)} & (\%) & ($\mu$s) & ($\mu$s)\\\hline
Hydrogen & 894.819 & 173.73 & 950.25 & 15.46 & 0.890 & 0.885(4)\\
Deuterium & 895.597 & 175.91 & 46.10 & 79.24 & 4.504 & 4.807(18)\\
$^{13}$C at C$_{\rm S}$ (strong hyperfine) & 894.888 & 173.75 & 935.38 & 15.67 & 0.902 & 0.904(1)\\
$^{13}$C at C$_{\rm W}$ (weak hyperfine) & 894.845 & 173.76 & 911.06 & 16.02 & 0.922 & 0.921(1)\\
$^{13}$C at both sites & 894.915 & 173.78 & 900.29 & 16.18 & 0.931 & 0.929(1)\\
\end{tabular}
\end{ruledtabular}
\end{table*}

\emph{Computational workflow.} We used our AI agent LatticeMind (versions 0.5.2 through 0.6.1)\cite{latticemind} to prepare workflows, check inputs, coordinate atomic displacements across codes and cells and launch the DFT solvers. Within LatticeMind, OpenAI GPT Astra (versions 6, 6.2 and 6.3) and Anthropic Claude Opus 5.5 serve as the large language model (LLM) agents. Further details of LatticeMind are given in Ref.~\onlinecite{latticemind}.

\begin{figure*}[t]
\centering
\includegraphics[width=\textwidth]{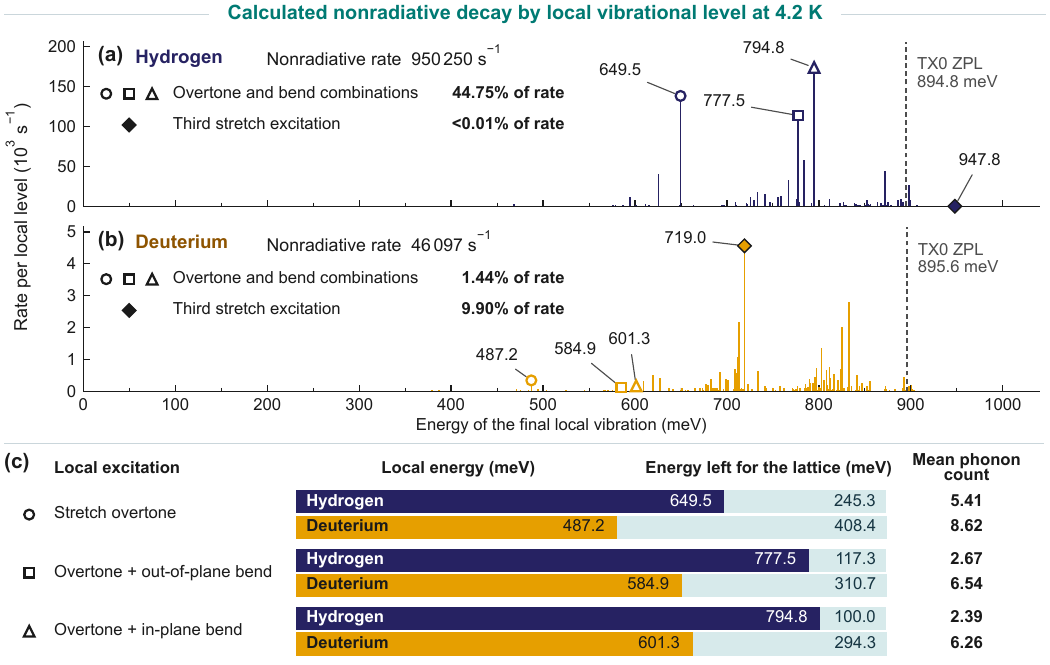}
\caption{How local vibrations and the lattice share the energy. (a),(b) Each line gives the nonradiative rate into one local level, summed over lattice excitations and weighted by doublet populations. The vertical scales differ. Peak labels give energies in meV. Percentages give the combined share of the three open symbols and the separate share of the diamond. Dashed lines mark the calculated TX0 ZPL energies. (c) For each open symbol, the pale segment shows the energy left for the lattice in TX0. The last column gives the mean number of phonons emitted, including both doublets. The mean increases in D for all three levels.}
\label{fig:levels}
\end{figure*}

\section{Results and discussion}\label{sec:results}

\subsection{Why deuterium increases the photon yield}\label{sec:lifetimes}
At 4.2~K deuteration increases the calculated radiative rate by only 1.25\% but slows nonradiative decay by a factor of 20.6 [Fig.~\ref{fig:isotopes}(a)]. The lifetime rises from 0.890 to 4.504~$\mu$s. The ratio $\tau_{\rm D}/\tau_{\rm H}$ is 5.06, compared with 5.43 measured (Table~\ref{tab:five}). Of every 100 excitations, about 15 produce a photon in H and 79 in D. Only photons that leave the center in its vibrational ground state appear in the ZPL. These constitute 22.86\% of the light in both isotopes, close to the measured $23(1)\%$ for H.\cite{bergeron2020} The number of zero-phonon photons per 100 excitations thus rises from 3.5 to 18 (Supplementary Sec.~\textcolor{black}{\ref*{S-sec:updatedTests}}).

In D one excitation in five is still lost. Kazemi \textit{et al.}\ calculated a roughly 285-fold reduction in nonradiative decay for the stretch alone. Assuming a common radiative rate and using the measured lifetimes, they inferred a D yield near 98\%.\cite{kazemi2026} With several vibrations sharing the energy, a nonradiative rate of $4.61\times10^4$~s$^{-1}$ still competes with emission at $1.76\times10^5$~s$^{-1}$ in D.

For H the radiative lifetime $1/\kr=5.76~\mu$s slightly exceeds previous estimates of 1.3--5~$\mu$s.\cite{dhaliah2022,kazemi2026} Our bulk yield falls below the 23.4\% lower bound that Johnston \textit{et al.}\ inferred for a single center by comparing its measured cavity enhancement with the simulated maximum.\cite{johnston2024} The difference remains unresolved. A bulk yield measurement on both isotopes in one sample would test the predicted loss in D.

Carbon substitution probes smaller shifts [Fig.~\ref{fig:isotopes}(b)]. At $\eta=5$~meV, $^{13}$C at C$_{\rm S}$, C$_{\rm W}$ or both lowers the total rate by 1.3\%, 3.5\% and 4.4\%, compared with 2.1\%, 3.9\% and 4.7\% measured. At 2~meV all three shifts reverse sign. The D/H lifetime ratio remains between 4.96 and 5.06 for both basis sizes ($n=12,14$) and all four Gaussian widths (Supplementary Sec.~\textcolor{black}{\ref*{S-sec:updatedTests}}).

\begin{figure*}[t]
\centering
\includegraphics[width=\textwidth]{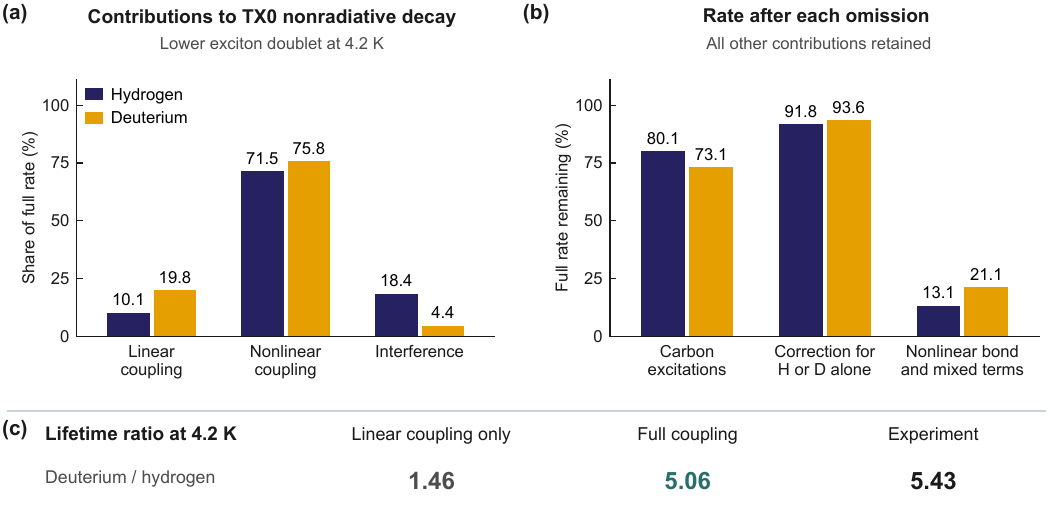}
\caption{Effect of nonlinear electron--phonon coupling. (a) Each contribution is a percentage of the full TX0 nonradiative rate. Linear and nonlinear amplitudes interfere constructively in both isotopes. (b) Rate remaining after suppressing carbon excitations, omitting $P_j$, or omitting both $B_j$ and the mixed terms in Eq.~\eqref{eq:field}. (c) The lifetime ratio $\tau_{\rm D}/\tau_{\rm H}$ includes both doublets. Only the nonradiative coupling changes between calculations. The experimental ratio uses the lifetimes of Kazemi \textit{et al.}\cite{kazemi2026}}
\label{fig:coupling}
\end{figure*}

\subsection{Energy sharing between local and lattice vibrations}\label{sec:res_energy}

Deuteration barely changes the energy released in decay. The calculated ZPL energy rises by 0.778~meV, close to the measured shift of 0.745~meV.\cite{kazemi2026} Yet the stretch energy falls by 87~meV, from 334.28 to 247.05~meV.

Each line in Fig.~\ref{fig:levels}(a),(b) gives the rate into one local level, summed over all ways the lattice can absorb the remaining energy. To label these mixed levels we follow the strongest energy-weighted stretch transition twice to identify the first overtone, then each bend once to identify the combinations. Recombination reaches each level in one step (Supplementary Sec.~\textcolor{black}{\ref*{S-sec:updatedLevels}}).

Three levels carry 45\% of the H nonradiative rate. The stretch overtone lies at 650~meV. Combining it with the out-of-plane or in-plane bend gives levels at 778 and 795~meV. Other levels between 600 and 800~meV carry another 33\%. In D the corresponding three levels fall to 487, 585 and 601~meV and carry only 1.4\%. These three pathways explain 47\% of the drop in nonradiative rate on deuteration. The other 53\% is spread over many levels. Accounting for 90\% of the rate requires 39 levels in H and 177 in D.

The overtone leaves 245~meV for the lattice in H and 408~meV in D [Fig.~\ref{fig:levels}(c)]. Since each phonon carries at most about 70~meV, more phonons must be emitted at once in D, making this transition less probable. Weighting each transition by its rate gives a mean of 5.41 phonons for the H overtone and 8.62 for the D overtone (Supplementary Sec.~\textcolor{black}{\ref*{S-sec:revLevels}}). Each stretch--bend combination emits about four more phonons on average in D. Modes above 40~meV account for 49\% of the total Huang--Rhys factor in Fig.~\ref{fig:motion}(g) but absorb 79\% of the lattice energy accompanying the H overtone.

Deuteration also opens a decay path through the second stretch overtone (the third stretch excitation). In H it lies at 948~meV, above the calculated TX0 ZPL energy, and contributes negligibly. In D it falls to 719~meV and accounts for 9.9\% of nonradiative decay, the largest share of any single level in D.

\begin{figure*}[t]
\centering
\includegraphics[width=\textwidth]{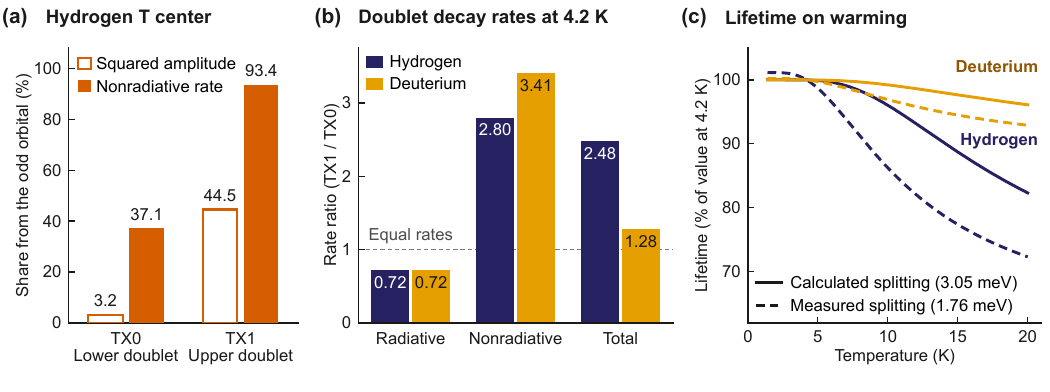}
\caption{Why warming shortens the lifetime. (a) In H the odd orbital carries 3.2\% of the squared hole amplitude in TX0 and accounts for 37\% of its nonradiative decay. (b) Bars give the TX1 rate divided by the TX0 rate. The dashed line marks equal rates. (c) Lifetimes relative to their values at 4.2~K. Solid curves use the calculated splitting. For dashed curves we recalculate TX1 decay and population transfer at the measured splitting\cite{bergeron2020} with the TX0 ZPL energy fixed.}
\label{fig:hole}
\end{figure*}

\subsection{How nonlinear electron--phonon coupling drives decay}\label{sec:coupling}

We next identify the part of the electronic coupling that makes these transitions probable. We first keep only the terms linear in displacement in Eq.~\eqref{eq:field}, including the linear term in $P_j$. The lifetimes are then 3.706~$\mu$s for H and 5.404~$\mu$s for D. Restoring the higher powers raises the lifetime ratio from 1.46 to 5.06, close to the measured 5.43 [Fig.~\ref{fig:coupling}(c)]. We keep the same anharmonic states, ZPL energies, hole, photon rates and transfer rates in both calculations.

Nonlinear coupling increases the TX0 nonradiative rate by a factor of 9.9 in H and 5.1 in D [Fig.~\ref{fig:coupling}(a)]. Linear and nonlinear terms can reach the same final state. Their constructive interference supplies 18.4\% of this rate in H and 4.4\% in D. Most of the increase comes from the nonlinear response of the bond and its influence on neighboring atoms. Omitting both leaves just 13\% of the H rate. Omitting the entire correction $P_j$ for H motion alone leaves 92\% [Fig.~\ref{fig:coupling}(b)]. Carbon motion opens further paths. Restricting the three coordinates in Fig.~\ref{fig:motion}(d)--(f) to their lowest states preserves their zero-point motion but lowers the TX0 nonradiative rate by 20\% in H and 27\% in D (Supplementary Sec.~\textcolor{black}{\ref*{S-sec:revAblation}}).

\subsection{Vibrations that couple to the hole}\label{sec:res_rule}

The orbital character of the hole matters because of the mirror symmetry. Reflection in the mirror plane reverses the sign of the electron orbital $\app$. It preserves the C--H stretch and reverses the perpendicular bend. Contributions from opposite sides of the plane cancel unless the mirror parities of the hole orbital $P_h$, motion $P_\nu$ and electron orbital $P_e$ satisfy
\begin{equation}
 P_hP_\nu P_e=+1 .
 \label{eq:rule}
\end{equation}
With $P_e=-1$, the stretch couples to the odd hole orbital and the perpendicular bend to the even orbitals. For products of displacements we multiply their parities. The square of the perpendicular bend is therefore even and couples to the odd orbital. The bend can also accept energy in a transition driven by another motion.

Spin--orbit coupling mixes the hole's orbital and spin components. We apply Eq.~\eqref{eq:rule} to the spatial orbitals and sum over spin and both members of each doublet. At zero stress the even and odd contributions then add independently. The odd orbital contributes disproportionately to nonradiative decay in H [Fig.~\ref{fig:hole}(a)]. In TX0 it accounts for 3.2\% of the squared hole amplitude at the defect. Repeating the calculation with this orbital alone gives 37\% of the nonradiative rate. In TX1 the corresponding percentages rise to 44.5\% and 93\%.

The squared hole amplitude in TX1 is only 52\% of that in TX0. Yet in H, TX1 decays nonradiatively 2.80 times as fast and emits photons at 72\% of the TX0 rate. The total TX1 rate exceeds the TX0 rate by a factor of 2.48 in H and only 1.28 in D, where light emission dominates TX0 decay [Fig.~\ref{fig:hole}(b)].

\begin{figure*}[t]
\includegraphics[width=\textwidth]{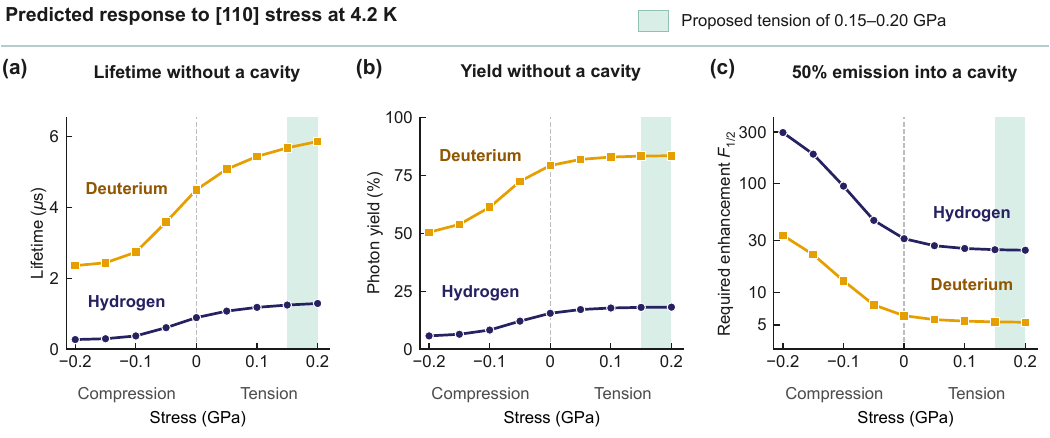}
\caption{Stress normal to the mirror plane changes the photon yield. We hold the TX0 ZPL energy and local couplings fixed. Circles and squares denote H and D. Dashed lines mark zero stress. (a),(b) Tension increases both lifetime and yield without a cavity. (c) Added emission rate needed to direct half the excitations into a [110]-polarized cavity mode, in units of the original polarized TX0 zero-phonon rate. The scale is logarithmic. Shading marks the proposed range of tension.}
\label{fig:predictions}
\end{figure*}

\subsection{Accuracy of the calculated rates}\label{sec:tests}

The two stretch energies and the TX0 binding energy agree with spectroscopy to within 0.7\% (Table~\ref{tab:spectrum}). The absolute rates also depend on how much energy the lattice must absorb and how strongly local motion couples the electronic states.
\begin{table}[!tbp]
\caption{Comparison with spectroscopy at zero stress. Energies are in meV. The isotope shift is the D ZPL energy minus the H ZPL energy. The zero-phonon fraction is the percentage of H photons emitted in that line.}
\label{tab:spectrum}
\begin{ruledtabular}
\begin{tabular}{lrr}
Quantity & Calculation & Experiment\\\hline
C--H stretch & 334.28 & 333.14\cite{kazemi2026}\\
C--D stretch & 247.05 & 245.45\cite{kazemi2026}\\
TX0 binding & 34.99 & 35.0(1)\cite{bergeron2020}\\
TX1--TX0 splitting & 3.05 & 1.76\cite{bergeron2020}\\
Hydrogen ZPL energy & 894.82 & 935.06\cite{bergeronchar}\\
Isotope shift & $+0.778$ & $+0.745$\cite{kazemi2026}\\
Zero-phonon fraction (\%) & 22.86 & 23(1)\cite{bergeron2020}\\
\end{tabular}
\end{ruledtabular}
\end{table}
The calculated hydrogen ZPL lies 40~meV below experiment. For the 795~meV level in Fig.~\ref{fig:levels}(c), the lattice must absorb 100~meV at the calculated ZPL energy and 140~meV at the measured energy. Using measured TX0 ZPL energies at fixed doublet splitting gives a lifetime ratio of 3.94 and an H decay rate 27\% below experiment. Several approximations may contribute to the difference in ZPL energy, including the treatment of electron correlation and the finite supercell. Even at the measured ZPL energies, the ratio of 3.94 remains far above the 1.46 obtained with linear coupling.

Cell size affects the local coupling. For three in-plane motions we sum the squared PBE couplings and multiply by cell volume. This quantity falls by 24\% from 514 to 1002 atoms. The periodic hole model alone allows a decrease of at most 7.4\% (Supplementary Sec.~\textcolor{black}{\ref*{S-sec:updatedSize}}). The effect on the many-electron rates remains uncertain. Varying how we scale the couplings changes the absolute lifetimes but leaves the H nonradiative rate about twenty times that of D (Supplementary Sec.~\textcolor{black}{\ref*{S-sec:nonlinear}}).

\subsection{Temperature as a test of the upper doublet}\label{sec:temperature}

Warming populates the faster-decaying TX1 doublet. We vary the transfer rates with temperature, keeping each doublet's decay rates fixed. Both the calculated splitting of 3.05~meV and the measured 1.76~meV give less than 1\% in TX1 at 4.2~K. At 20~K the calculated splitting gives 14.5\% in TX1. We predict that the H lifetime falls from 0.890 to 0.733~$\mu$s and the D lifetime from 4.504 to 4.33~$\mu$s [Fig.~\ref{fig:hole}(c)].

At the measured splitting the TX1 population reaches 26.5\% at 20~K. Recalculating population transfer and TX1 decay for this splitting gives 0.636~$\mu$s for H and 4.18~$\mu$s for D. Measuring the splitting and both lifetimes in one sample would test whether TX1 explains the stronger temperature dependence in H.

\subsection{Using stress to increase photon emission into a cavity}\label{sec:res_stress}
Stress changes the orbital character of the hole even at 4.2~K. We convert uniaxial stress to strain using the elastic compliances of silicon,\cite{wortman1965} add the strain interaction to the six-band Hamiltonian and recalculate the hole states, splitting, population transfer and decay. We hold the TX0 ZPL energy and local couplings fixed (Supplementary Sec.~\textcolor{black}{\ref*{S-sec:revStress}}).

In D, compression of 0.20~GPa perpendicular to the mirror plane increases the odd orbital's contribution to the squared TX0 hole amplitude from 3.2\% to 49\%. Photon emission speeds up, but the nonradiative rate increases more than fourfold. The lifetime falls from 4.50 to 2.36~$\mu$s and the photon yield from 79\% to 50\% [Fig.~\ref{fig:predictions}(a),(b)]. Tension of 0.20~GPa reduces this contribution to 0.4\%, lengthens the lifetime to 5.87~$\mu$s and raises the yield to 83\%. The direction matters. Rotating the tensile axis from the mirror normal [110] to [001] lowers the yield to 42\%.

Among the three axes and stresses studied, both isotopes give the highest TX0 zero-phonon yield at 0.15--0.20~GPa tension along [110], or 0.09--0.12\% axial strain. The longer lifetime may limit the repetition rate. A cavity selects a polarization as well as a frequency. In H, 91\% of TX0 zero-phonon emission is polarized along [110] at zero stress. Applying 0.20~GPa along this axis lowers that fraction to 26\% in compression and raises it to 99\% in tension.

We next estimate the enhancement needed to direct half the excitations into one cavity mode. Let $z$ be the probability per excitation of emitting a TX0 zero-phonon photon in the selected polarization without a cavity. A resonant cavity adds a rate $F$ times the original rate for these photons. With all other channels fixed, the required enhancement before collection losses is $F_{1/2}=1/z$ (Supplementary Sec.~\textcolor{black}{\ref*{S-sec:revCavity}}). At zero stress a [110]-polarized mode requires $F_{1/2}=31$ for H and 6.1 for D. In D, tension of 0.20~GPa lowers the threshold to 5.3 and compression raises it to 33.5 [Fig.~\ref{fig:predictions}(c)]. One can test this prediction on a single center by reversing the load and comparing photon counts after retuning the cavity to TX0.

\section{Conclusions}\label{sec:conclusions}

Replacing H with D in the silicon T center lengthens the lifetime because it suppresses nonradiative decay while leaving photon emission almost unchanged. The lower C--D stretch energy requires the emission of more phonons in one transition. The stretch overtone and two bend combinations account for 47\% of the decrease in the nonradiative rate. Many weaker transitions account for the rest.

The strength of these transitions depends on how the electronic coupling changes as the atoms move. With the same anharmonic vibrations, including nonlinear coupling raises the D/H lifetime ratio from 1.46 to 5.06 [Fig.~\ref{fig:coupling}(c)]. This is the central result of this work. Treating the vibrations anharmonically is not sufficient when the electronic coupling is kept to linear order. Nonlinear electron--phonon coupling is responsible for most of the isotope effect on the lifetime. We obtain 0.890~$\mu$s for H and 4.504~$\mu$s for D at 4.2~K. The H lifetime is sensitive to the ZPL energy and local coupling. Measuring the predicted rise in photon yield from 15\% to 79\% would test how the two decay channels compete.

We propose two experimental tests of the role of the hole. Warming from 4.2 to 20~K populates the upper doublet and should shorten the lifetime by 18\% in H and 4\% in D. At a single deuterated center, stress normal to the mirror plane should change the cavity enhancement needed to direct half the excitations into a mode polarized along that axis. At 0.20~GPa we predict a sixfold drop in this threshold, from 33.5 in compression to 5.3 in tension.

\section*{Supplementary Material}

The supplementary material provides details of the electronic structure calculations, the construction of the six-coordinate anharmonic potentials, the bound-hole model and the evaluation of the radiative and nonradiative decay rates. It also describes the calculations of isotope, temperature and stress effects, together with the numerical tests. A program for evaluating the six-coordinate potentials is included.

\begin{acknowledgments}
We gratefully acknowledge financial support from the NSERC of Canada and the FRQNT of Quebec (H.G.). The authors thank the Digital Research Alliance of Canada for substantial computational allocations on Rorqual and Trillium that made this work possible. This work benefits from the co-authors' RQMP membership \url{https://doi.org/10.69777/309032}.
\end{acknowledgments}

\section*{Author Declarations}
\subsection*{Conflict of Interest}
The authors have no conflicts to disclose.

\subsection*{Author Contributions}
\textbf{Nathaniel M.\ Vegh}: Conceptualization (equal); Data curation (lead); Formal analysis (lead); Investigation (lead); Methodology (lead); Software (equal); Validation (lead); Visualization (lead); Writing -- original draft (lead); Writing -- review \& editing (lead).
\textbf{Zhanghao Zhouyin}: Conceptualization (supporting); Methodology (supporting); Software (equal); Writing -- review \& editing (supporting).
\textbf{Hong Guo}: Conceptualization (equal); Funding acquisition (lead); Resources (lead); Supervision (lead); Writing -- review \& editing (supporting).

\section*{Data Availability}
The article and supplementary material provide the theoretical framework, computational methods and numerical results supporting this study. Additional data are available from the corresponding author upon reasonable request, subject to applicable software licensing restrictions.

\bibliography{refs}

\end{document}


\makeatletter
\@booleanfalse\titlepage@sw
\def\frontmatter@abstract@produce{\par\addvspace{\frontmatter@preabstractspace}}
\def\frontmatter@affiliationfont{\frontmatter@@indent\small\it}
\makeatother
\title{Supplementary Material for ``The hydrogen--deuterium isotope effect\texorpdfstring{\\}{ }in the silicon T center: Microscopic mechanisms from first principles''}
\author{Nathaniel M.\ Vegh}
\affiliation{\mbox{Department of Physics, McGill University, Montr\'eal, QC H3A 2T8, Canada}}
\affiliation{\mbox{Nanoacademic Technologies Inc., Montr\'eal, QC H3A 1E7, Canada}}
\author{Zhanghao Zhouyin}
\affiliation{\mbox{Department of Physics, McGill University, Montr\'eal, QC H3A 2T8, Canada}}
\author{Hong Guo}
\affiliation{\mbox{Department of Physics, McGill University, Montr\'eal, QC H3A 2T8, Canada}}
\date{21 December 2026}
\maketitle

\noindent\textbf{Overview of the lifetime calculation}\par\smallskip
When a bound electron and hole recombine, the center can emit light or transfer all its energy to vibrations. We calculate both rates for the lower and upper exciton doublets (TX0 and TX1), then follow the populations as the exciton moves between them and decays.

\medskip
\noindent Section~\ref{sec:updatedVib} describes the construction of the vibrational potentials and the evaluation of the zero-phonon line energies. Sections~\ref{sec:updatedHole} and \ref{sec:updatedRates} establish the bound-hole states and transition amplitudes. Section~\ref{sec:updatedTests} combines doublet decay rates, such as those for H and D in main-text Table~\ref*{M-tab:doublets}, with the population transfer rates to obtain the isotope-dependent lifetimes and photon yields in main-text Table~\ref*{M-tab:five}. Sections~\ref{sec:updatedLevels} and \ref{sec:revStress} examine the microscopic decay pathways and the response to temperature, stress and cavity enhancement.

\medskip
{\fontsize{10.5}{13}\selectfont
\newcommand{\tocline}[2]{\noindent\hyperref[#1]{\textbf{#2}}\dotfill\pageref{#1}\par}
\newcommand{\tocsub}[2]{\noindent\hspace*{1.2em}\hyperref[#1]{#2}\,\dotfill\,\pageref{#1}\par}
\tocline{sec:updatedVib}{S1. Vibrations and the ZPL energy}
\tocsub{sec:cell}{A. Choice of cell and force constants}
\tocsub{sec:coordinates}{B. Six anharmonic coordinates}
\tocsub{sec:evaluator}{C. Evaluating the potentials and solving for the vibrations}
\tocsub{sec:updatedGap}{D. Zero-point energy and residual forces}
\tocline{sec:updatedHole}{S2. The bound hole and supercell size}
\tocsub{sec:toc1}{A. Electron density and valence orbitals}
\tocsub{sec:periodic}{B. From the DFT valence states to the periodic hole}
\tocsub{sec:extent}{C. Binding and spatial extent of the isolated hole}
\tocsub{sec:revTransfer}{D. Orbital weights at the defect}
\tocsub{sec:acoustic}{E. Population transfer between TX0 and TX1}
\tocsub{sec:updatedSize}{F. Transfer between cells of 218, 514 and 1002 atoms}
\tocline{sec:updatedRates}{S3. From electronic transitions to a lifetime}
\tocsub{sec:revElectronic}{A. Electronic states and linear coupling}
\tocsub{sec:nonlinear}{B. Nonlinear electron--phonon coupling}
\tocsub{sec:light}{C. From the transition current to a dipole}
\tocsub{sec:revKinetics}{D. Rate matrices, lifetime and photon yield}
\tocline{sec:updatedTests}{S4. Isotope-dependent lifetimes and photon yields}
\tocsub{sec:updatedExample}{A. Evaluation of the hydrogen lifetime}
\tocsub{sec:toc2}{B. Isotope shifts and zero-phonon emission}
\tocline{sec:updatedLevels}{S5. Vibrations that absorb the energy}
\tocsub{sec:toc3}{A. Identifying a stretch or a bend in a mixed state}
\tocsub{sec:revLevels}{B. Phonons emitted with each local excitation}
\tocsub{sec:revAblation}{C. Contributions of nonlinear coupling and carbon motion}
\tocline{sec:revStress}{S6. Stress, temperature and photon collection}
\tocsub{sec:toc4}{A. Response of the bound hole to uniaxial stress}
\tocsub{sec:toc5}{B. Thermal population of the upper doublet}
\tocsub{sec:revCavity}{C. Photons in a selected cavity mode}
}
\clearpage

\noindent\textbf{Reference conditions.}
H and D denote centers with two $^{12}$C atoms and hydrogen or deuterium. C$_{\rm W}$ binds H or D. C$_{\rm S}$ hosts the unpaired electron in the ground state. All three $^{13}$C variants retain H. We use zero stress, 4.2~K, calculated zero-phonon line (ZPL) energies, $n=14$ functions per bond coordinate and a Gaussian standard deviation of 5~meV unless stated otherwise.

\section{Vibrations and the ZPL energy}\label{sec:updatedVib}

The zero-phonon line (ZPL) energy is the gap between the lowest vibrational levels of the bound exciton TX and the ground state T$^0$. We relax each electronic state separately, then solve for the vibrations on both surfaces. This gives the zero-point correction to the gap and the states for the decay rates in Sec.~\ref{sec:updatedRates}.

\subsection{Choice of cell and force constants}\label{sec:cell}

We need a cell large enough to distinguish the defect from its periodic images. We displace atoms within 6.5~\AA\ of the carbon midpoint and retain bulk Si force constants out to 7~\AA. A cube of side $L$ must therefore satisfy $L/2>7$~\AA. Replacing one Si by C$_2$H in cubes two, three or four conventional cells across gives 66, 218 or 514 atoms. At a lattice constant of 5.469~\AA\ the first two half-widths are 5.469 and 8.204~\AA. We use 218 atoms for the force-constant matrices and 66 for local bond scans. Section~\ref{sec:updatedSize} tests electronic couplings in larger cells.

\emph{Matching sites.} We use the PBE lattice constant of 5.469~\AA\ for the VASP force-constant matrices and both size comparisons (main-text Table~\ref*{M-tab:workflow}). The 66-atom RESCU calculations and valence projections in Sec.~\ref{sec:updatedHole} use the experimental Si value of 5.431~\AA.\cite{codata2022} To match sites we center each cell on the carbon midpoint and scale the RESCU lattice coordinates by $5.469/5.431$. We retain forces at the original geometries. Only the harmonic average in Sec.~\ref{sec:coordinates} uses 1730 atoms.

\emph{Local forces.} In the 16.407~\AA\ cube we relax T$^0$ and TX with HSE06\cite{heyd2003,krukau2006} in VASP\cite{kresse1996} at $\Gamma$ with a 400~eV cutoff. For TX we promote a spin-down electron from the highest occupied valence orbital to the defect orbital and fix that occupation. The relaxed electronic energies differ by 897.62855~meV.

In each electronic state we displace H and each carbon separately by $\pm h$ along each Cartesian axis, with $h=0.030$~\AA. These 36 HSE06 calculations give the forces on all 218 atoms. Central differences give nine columns of the force-constant matrix on each surface. We symmetrize the $9\times9$ C$_2$H block $A$ and denote the Si--C$_2$H block by $B$.

\emph{Si--Si force constants.} The nine columns leave the Si--Si block undetermined. We assume that the effective Si--Si force constants $S_{\rm Si}$ after relaxation of C$_2$H are common to both surfaces. We obtain them for T$^0$ with PBE in VASP. We displace each of the 51 atoms in the defect sphere (C$_2$H and 48 Si) by $\pm0.010$~\AA\ along each Cartesian axis. For pairs among the 167 exterior Si atoms we use bulk force constants from a 216-atom Si cell with the same step and a 7~\AA\ cutoff. We subtract the mean displacement of the exterior atoms and apply the transpose of this projection to the forces.

To account for local relaxation we subtract $B_{\rm PBE}A_{\rm PBE}^{-1}B_{\rm PBE}^T$ from the PBE Si--Si block to obtain $S_{\rm Si}$. Adding $BA^{-1}B^T$ with the HSE06 blocks of each state gives its full Si--Si block. For force component $F_i$ and displacement direction $\hat e_j$, the central difference and the complete matrix are
\begin{equation}
 K_{ij}=\frac{F_i(-h\hat e_j)-F_i(+h\hat e_j)}{2h},\qquad
 K_*=\begin{pmatrix} A&B^T\\ B&S_{\rm Si}+BA^{-1}B^T\end{pmatrix}.
 \label{eq:updatedK}
\end{equation}
After mass weighting, each $K_*$ gives three translational zero modes and 651 positive vibrational frequencies.

\subsection{Six anharmonic coordinates}\label{sec:coordinates}

\emph{Local motions.} For each isotope composition we start with the six highest-frequency modes of the 66-atom PBE ground state in RESCU. The matrix $\mathcal B$ maps their mass-weighted amplitudes to the displacement $b=(s,u,v)$ of H relative to C$_{\rm W}$ in \AA. The axes run along the bond, across it in the mirror plane and normal to the plane. The minimum-norm amplitudes for fixed $b$ are $\mathcal B^+b$, where $+$ denotes the Moore--Penrose inverse. Diagonalizing the force-constant matrix for motions that leave $b$ unchanged gives three carbon motions. Their dimensionless oscillator coordinates $y$ complete $x=(b,y)$ [main-text Fig.~\ref*{M-fig:motion}(a)--(f)].

\emph{Embedding in the 218-atom cell.} We restrict the six vectors to the 48 sites shared with the 51-site sphere, orthonormalize by mass-weighted QR factorization and fill the remaining entries with zeros to form $A_0$. Let $M$ denote the mass matrix, $T$ the normalized mass-weighted translations and $R^TR$ the original six-coordinate mass matrix, with $R$ upper triangular. Removing translations gives $B_0$. We preserve the kinetic energy in the Cartesian map $U$ and use the mass matrix to project a displacement $\delta r$ onto the six coordinates,
\begin{equation}
 B_0=(I-TT^T)A_0,\qquad U=M^{-1/2}B_0(B_0^TB_0)^{-1/2}R,\qquad
 x=(U^TMU)^{-1}U^TM\,\delta r .
\end{equation}

\emph{Lattice modes.} We diagonalize $M^{-1/2}K_*M^{-1/2}$ on each surface in the space orthogonal to $T$ and $M^{1/2}U$. The 645 harmonic modes can change frequency and direction on excitation. They enter the ZPL energy and transition sums. We neglect their dynamical coupling to $x$ and calculate the static effect of the lattice separately below. For main-text Fig.~\ref*{M-fig:motion}(g) we project the mass-weighted shift in equilibrium geometry onto each ground-state mode.

\emph{Local potential.} To couple stretching, bending and carbon motion, we write each potential as
\begin{equation}
 V(x)=a(b)+[f_{su}(s,u)+f_{sv}(s,v)+f_{uv}(u,v)]^Ty
       +\tfrac12 y^TC(s)y+p(\rho^Tx).
\end{equation}
Here $a$ describes the C--H bond, the three $f$ terms give gradients along $y$, $C$ gives the curvature matrix in $y$ and $p$ adds C--C anharmonicity. In main-text Eq.~\textup{(\ref*{M-eq:local})} these four terms are written $V_{\rm CH}$, $\bm g^T\bm y$, $\tfrac12\bm y^T\kappa\bm y$ and $V_{\rm CC}$.

\emph{C--H bond.} Moving only H in the 66-atom cell, we calculate both electronic energies with PBE in RESCU. We fit an extended Morse potential to ground-state energies at 12 bond lengths. At 157 geometries we fit ground-state bend and stretch--bend terms through sixth degree in the bends and the excitation energy through third degree. We impose mirror symmetry and convert $b$ to the extension and two bend arc lengths relative to the 66-atom reference bond of 1.12429~\AA.

\emph{Local electron correlation.} To refine $a(b)$ we cut two finite clusters from the relaxed 66-atom PBE ground state. Both are neutral doublets. Cluster $S$ contains C$_2$H and its four Si neighbors. Cluster $L$ adds the 12 second-shell Si atoms. Capping each severed bond with H at 1.48~\AA\ from the boundary Si gives $S=\mathrm{Si}_4\mathrm C_2\mathrm H_{13}$ and $L=\mathrm{Si}_{16}\mathrm C_2\mathrm H_{37}$. In both clusters we move only the defect H to the same 31 positions, 12 on the bond axis and 19 off it.

In Psi4\cite{smith2020psi} we use coupled-cluster theory [CCSD(T)]\cite{raghavachari1989} for $S$ and second-order perturbation theory (MP2)\cite{moller1934} for the effect of the second shell. With all energies relative to $b=0$, we add the same ground-state correction to both periodic PBE surfaces,
\[
 \delta V=E^S_{\rm CCSD(T)}+(E^L_{\rm MP2}-E^S_{\rm MP2})-E^L_{\rm PBE}.
\]
We use frozen cores and density fitting for correlated calculations. On C and the defect H we use cc-pVQZ for CCSD(T) and cc-pVTZ otherwise. We use cc-pVDZ on Si and terminal H. The 13-term fit to $\delta V$ has a root mean square residual of 4.31~meV and uses no measured vibrational energies.

\emph{Coupling to carbon motion.} Of the 157 geometries, 149 lie in the $su$, $sv$ or $uv$ planes. We project their forces onto the carbon motions, moving H with C$_{\rm W}$ to preserve $b$. To obtain the $f$ terms we combine cubic splines on these planes, subtract duplicate axis terms and remove the constant and linear parts of each gradient.

For $C(s)$ we displace the other carbon C$_{\rm S}$ by $\pm0.040$~\AA\ along the C--C bond and the mirror normal on both surfaces at $s=-0.30,-0.20,-0.10,0,0.10,0.20,0.35,0.55$~\AA. We subtract the force-constant columns at $s=0$, impose mirror symmetry and interpolate the projected changes by cubic splines. Outside the scans we hold both responses at their endpoint values.

\emph{C--C bond.} For the linear change $q_c=\rho^Tx$ in C--C separation we use $p(q_c)=t q_c^3/6+(7t^2/9k)q_c^4/24$. The even part of the force response to $\pm0.010$~\AA\ Cartesian displacements of both carbons in the 218-atom PBE ground state gives $t=-135.043$~eV/\AA$^3$. For unmeasured components with three distinct indices we assume an axially symmetric pair interaction. A Morse expansion with stiffness $k=26.773$~eV/\AA$^2$ gives the quartic coefficient.

\emph{Lattice zero-point motion.} Stretching the C--H bond changes the stiffness of the surrounding lattice. We calculate this change $\delta K(s)$ in the 218-atom PBE ground-state force-constant matrix at $s=-0.15,0,0.15,0.30,0.45$~\AA. For TX we add the difference between surfaces from the carbon scans. We add $\tfrac12\operatorname{tr}[Z^T\delta K(s)Z]$ to $a$. Here $Z$ contains the isotope-dependent zero-point displacements of the 5181 lower modes of a 1730-atom harmonic embedding projected onto the 218 sites.

\emph{Cubic terms in TX.} Opposite H displacements constrain third derivatives. For the H force difference $\bm F$ (TX minus T$^0$), HSE06 at $h=0.030$~\AA\ gives
\begin{equation}
 \bm C_j=[2\bm F(0)-\bm F(h\hat e_j)-\bm F(-h\hat e_j)]/h^2.
\end{equation}
Subtracting the mean over directions cancels $\bm F(0)$. Let $(\xi,u',v')$ denote H displacements along the stretch direction and the two transverse directions. Here we use the 218-atom reference length $\ell=1.11650516$~\AA. With $r^2=(\ell+\xi)^2+u'^2+v'^2$, the extension and bend arc lengths are
\begin{equation}
 q=\big(r-\ell,\ \ell\,\mathrm{atan2}(u',\ell+\xi),\ \ell\arcsin(v'/r)\big).
\end{equation}
We evaluate the forces of each mirror-even cubic monomial by five-point differences (step 0.00005~\AA) and subtract their directional mean. Fitting the difference between the HSE06 and model values of $\bm C_j$ fixes three combinations of coefficients.

We add $\sum_{i\le j\le k} c_{ijk}\sqrt{m_{ijk}}\,q_i q_j q_k/6$ to the TX potential, where $m_{ijk}$ counts distinct permutations. In the order $(111,112,122,133,222,233)$ the minimum-norm coefficients in eV/\AA$^3$ (relative singular-value cutoff $10^{-6}$) are
\begin{equation}
 (-0.127315,\ 0.014217,\ 0.252171,\ 0.166599,\ -0.335377,\ 0.142638).
\end{equation}

\emph{Matching each minimum.} We project the relaxed geometry to obtain $x_*$ and set $K=U^TK_*U$. We use seven-point Lagrange interpolation along each axis of a uniform $56\times48\times48$ grid spanning $[-0.42,1.30]$~\AA\ in $s$ and $[-0.85,0.85]$~\AA\ in each bend. For $d=x-x_*$ we impose the minimum and curvature while preserving higher derivatives,
\begin{equation}
 \widetilde V(x)=V(x)-V(x_*)-\nabla V(x_*)^Td+
 \tfrac12 d^T[K-\nabla^2V(x_*)]d .
 \label{eq:updatedV}
\end{equation}

\subsection{Evaluating the potentials and solving for the vibrations}\label{sec:evaluator}

\emph{Evaluation of the potential.} For each isotope composition and electronic state, we evaluate the six-coordinate potential of Eq.~\eqref{eq:updatedV} relative to its minimum. The three bond coordinates are expressed in \AA\ and the three carbon oscillator coordinates are dimensionless. A program for evaluating the six-coordinate potentials is provided as supplementary material.

\emph{Local levels.} We solve the vibrational Schr\"odinger equation on each $\widetilde V$. Along each bond axis we retain the lowest $n$ eigenfunctions from a sinc discrete-variable calculation with the other axes fixed at the nodes nearest zero. In their product basis we diagonalize the bond Hamiltonian at fixed $y$, including mixed kinetic derivatives. We combine these states with three oscillators for $y$, contracting the C--C oscillator from 36 primitive states.

For bond excitation energy $\epsilon_b$, oscillator frequencies $\omega_i$ and original oscillator indices $j_i$, we retain products satisfying both $\sum_i j_i\le J$ and $\epsilon_b+\sum_i j_i\hbar\omega_i<E_{\rm cut}$. We diagonalize the coupled Hamiltonian with $(n,J,E_{\rm cut})=(14,5,1.69~\mathrm{eV})$ and compare with $(12,4,1.55~\mathrm{eV})$ in Sec.~\ref{sec:updatedTests}. Both rate sums include final local levels through 1.190~eV.

\subsection{Zero-point energy and residual forces}\label{sec:updatedGap}

For isotope $i$ on surface $\alpha$ ($g$ for T$^0$, $e$ for TX), we add the lowest six-coordinate energy $\epsilon_{\alpha i}$ and the zero-point energy $Z_{\alpha i}$ of the 645 harmonic modes to the relaxed electronic energy $E_\alpha^*$. The electronic gap already includes electron--hole attraction. We use the same vibrational surfaces for TX0 and TX1. Their ZPL energies differ only by the splitting $\Delta$ from Sec.~\ref{sec:extent},
\begin{equation}
 L_i=E_e^*-E_g^*+\epsilon_{ei}-\epsilon_{gi}+Z_{ei}-Z_{gi},
 \qquad L_{is}=L_i+s\Delta,\quad s=0,1 .
 \label{eq:updatedL}
\end{equation}
The zero-point shifts $-2.81$~meV for H and $-2.03$~meV for D give TX0 energies $L_i$ of 894.82 and 895.60~meV for the rates in Sec.~\ref{sec:revKinetics}.

The largest residual forces are 0.00855~eV/\AA\ for T$^0$ and 0.02261~eV/\AA\ for TX. Only TX exceeds the 0.010~eV/\AA\ target. After projecting out translations, we use the residual forces $\bm f$ and the pseudoinverse $K_*^+$ of the force-constant matrix to estimate remaining relaxation energies $\bm f^T K_*^+\bm f/2$ of 0.14 and 1.16~meV, respectively. We retain the calculated energies without extrapolation.

\section{The bound hole and supercell size}\label{sec:updatedHole}
A periodic calculation normalizes the hole in a finite cell. To predict recombination at an isolated defect, we need the amplitude of the extended hole near the electron. We solve the periodic and isolated problems in the same orbital basis and match their local amplitudes. The resulting weights enter the rates in Sec.~\ref{sec:updatedRates}.

\subsection{Electron density and valence orbitals}\label{sec:toc1}
The localized electron density $w(\mathbf r)$ sets the screened attraction and defines where we sample the hole. We normalize the electron pseudo-wavefunction from the 218-atom VASP HSE06 excited-state spinor calculation in a 16.407~\AA\ cube centered on the carbon midpoint. We sum the density over spin, omitting augmentation and the response of other electrons.

On an $87^3$ grid we average the density moments with their reflections under $J(x,y,z)=(-y,-x,z)$. We retain multipoles through order eight for the isolated hole. For the periodic hole and local overlap we use the spherical average $w_0(r)$. Shells 0.02~\AA\ wide give probabilities $w_j$ and density-weighted radii $r_j$. At wave number $q$ the Fourier transform is
\begin{equation}
 F(q)=\sum_j w_j\,\frac{\sin(qr_j)}{qr_j},\qquad F(0)=1 .
\end{equation}

In both calculations we expand the hole in three silicon $p$-like valence orbitals along the crystal axes. The kinetic energy in this basis is
\begin{equation}
 \mathcal K_{ij}(\mathbf k)=3.80998212
 \big[B k^2\delta_{ij}+(A-B-N)k_i^2\delta_{ij}+N k_i k_j\big].
\end{equation}
Here $\mathbf k=-i\nabla$ in \AA$^{-1}$. The prefactor is $\hbar^2/(2m_e)$ in eV\,\AA$^2$, where $m_e$ is the free-electron mass. The Si parameters $(\gamma_1,\gamma_2,\gamma_3)=(4.285,0.339,1.446)$ from Ref.~\onlinecite{dietl2001} give
$(A,B,N)=(\gamma_1+4\gamma_2,\gamma_1-2\gamma_2,6\gamma_3)=(5.641,3.607,8.676)$.

\subsection{From the DFT valence states to the periodic hole}\label{sec:periodic}
\emph{Orbital shifts.} We compare pristine Si with T$^0$ and T$^-$. The latter has two electrons in the defect orbital and no bound hole. At each geometry we use collinear HSE06 in RESCU,\cite{rescu2016} double-$\zeta$ polarized orbitals, norm-conserving pseudopotentials and a 0.30~bohr grid. For lattice constant $a=5.431020511$~\AA\ we use $L=3a$ and $\Omega=L^3$ for potential alignment and the periodic hole. For valence splittings we use the volume stored with the electronic states, $\Omega_{\rm el}=(16.293099991~\text{\AA})^3$.

To orient the three pristine $\Gamma$ valence states along the crystal axes we use their Fourier coefficients on the four $(\pm1,\pm1,\pm1)$ reciprocal vectors whose indices multiply to $+1$. For each spin we select the three states of the defect supercell with the largest projection onto this valence subspace. To align them with the pristine orbitals, we use the orthogonal part $Q$ of the real overlap matrix. For a singular value decomposition $U\Sigma V^T$, this polar factor is $UV^T$.

An electron energy $\epsilon_i$ above the mean $\bar\epsilon$ of these three states gives a negative hole shift. We multiply the hole shifts by volume, impose mirror symmetry and restore the mean shift $s$ to obtain the target matrix $D$ in eV\,\AA$^3$,
\begin{equation}
 D=\mathcal S\!\left[\Omega_{\rm el} Q
 \operatorname{diag}(\bar\epsilon-\epsilon_i)Q^T\right]+sI_3,\qquad
 \mathcal S(M)=(M+JMJ^T)/2 .
\end{equation}
We use spin down for the neutral center and average the two equivalent spin blocks for the negative center. Here $I_m$ denotes the $m$-dimensional identity.

\emph{Mean shift.} To align the potential zeros of different cells, we compare 169 Si sites farther than $0.375L$ from the carbon midpoint.\cite{kumagai2014} We shift the stored $(j+1)/103$ grid cyclically onto $j/103$ along each axis and average about each site with a 0.50~\AA\ Gaussian truncated at three standard deviations. Subtracting the potential at the nearest pristine site from the defect potential gives $\Delta v$. For mean pristine valence energy $\bar\epsilon_{\rm pristine}$, the volume-weighted shift is
\[
 s=\Omega\big(\bar\epsilon_{\rm pristine}-\bar\epsilon+
       \langle\Delta v-v_{\rm model}\rangle_{\rm far}\big).
\]
We subtract the long-range potential $v_{\rm model}$, which vanishes for the neutral center. For the negative center we use a zero-mean periodic point potential to define the isolated short-range interaction and a distributed potential for the periodic optical calculation. At reciprocal wave number $G\ne0$ their Fourier coefficients differ by
$4\pi c_{\rm Si}[1-F(G)]/(\Omega G^2)$ (point minus distributed), with $c_{\rm Si}=14.399645/11.7$~eV\,\AA. We take the charged target aligned with the point potential as $U_\infty$, assuming its short-range part transfers to an isolated center.

\emph{Periodic states.} To reproduce the orbital mixing and normalization of collinear DFT we omit spin--orbit coupling. For $\mathbf G=2\pi\mathbf m/L$, $|\mathbf m|\le15$ and $q=|\mathbf G-\mathbf G'|$, the Hamiltonian in eV is
\begin{equation}
 H_{\mathbf G\mathbf G'}=
 \delta_{\mathbf G\mathbf G'}\mathcal K(\mathbf G)
 +\frac{F(q)}{\Omega}
 \left[U-\chi\,\mathbf1_{q>0}\frac{4\pi c_{\rm Si}}{q^2}I_3\right].
\end{equation}
We set $\chi=0$ for the neutral reference and $\chi=1$ for the negative reference, omitting the Coulomb term at $q=0$. For each trial short-range matrix $U$ we collect the three lowest normalized eigenvectors in $X$ and their energies in the diagonal matrix $E$. Let $X_{\mathbf G}$ denote the block at $\mathbf G$. The orthogonal polar factor $B_0$ of $X_0$ aligns the states with the crystal axes. We vary the four independent entries of $U$ until $\Omega B_0EB_0^T=D$ for each reference.

Mirror symmetry gives each matrix the form
$M=\left(\begin{smallmatrix}h&j&k\\j&h&-k\\k&-k&l\end{smallmatrix}\right)$.
The first two rows give the DFT targets and the next two the interactions that reproduce them in the periodic cell. We use distributed-charge alignment for $D_{\rm negative}$. Point-charge alignment gives $U_\infty$ directly, changing only the diagonal. All entries are in eV\,\AA$^3$.
\begin{equation}
\begin{array}{lrrrr}
 &h&j&k&l\\ \hline
 D_{\rm neutral} &128.372131&19.780990&-2.846269&-2.072621\\
 D_{\rm negative}&171.613061&50.804299&-4.199457& 6.214885\\
 U_{\rm neutral} &158.304607&28.839940&-3.382433&-2.036911\\
 U_{\rm negative}&202.812641&71.680174&-4.431385&10.297773\\
 U_\infty        &214.261124&50.804299&-4.199457&48.862948
\end{array}
\end{equation}

\subsection{Binding and spatial extent of the isolated hole}\label{sec:extent}
For the isolated hole we restore both spins and solve the six-band Hamiltonian in main-text Eq.~\textup{(\ref*{M-eq:isolated})} with $U_\infty$ from the last row above. The kinetic matrix $\mathcal K$ acts on the three orbitals. For the spin--orbit term we use $(L_a)_{ij}=-i\epsilon_{aij}$, the Pauli matrices $\boldsymbol\sigma$ and $\Delta_{\rm so}=0.044$~eV. Here $\epsilon_{aij}$ is the Levi-Civita symbol. Both the attraction and the short-range interaction retain the angular dependence of $w(\mathbf r)$ in \AA$^{-3}$.

We expand each component in $r^\ell e^{-\alpha_j r^2}Y_{\ell m}$ with $0\le\ell\le16$, $\alpha_j=8\times10^{-5}(2.1)^j$~\AA$^{-2}$ and $0\le j\le12$. The lowest time-reversed pair, TX0, is bound by 34.99157~meV. TX1 lies $\Delta=3.05255$~meV higher. Only $\Delta$ enters Eq.~\eqref{eq:updatedL} because the electronic excitation energy already includes electron--hole attraction.

For main-text Fig.~\ref*{M-fig:extent} we sum the six squared amplitudes and average over the two partners of each doublet. For every cell size we integrate the same isolated density about the carbon midpoint. The spherical integrals are analytic. For crystal-aligned cubes of side 16.407, 21.876 and 27.345~\AA\ we use Gauss--Legendre quadrature over the six pyramids joining the midpoint to the faces.

\subsection{Orbital weights at the defect}\label{sec:revTransfer}
To preserve relative signs we average the hole amplitudes over $w_0(r)$ before squaring. The orbital axes for electronic transitions are the mirror normal and two in-plane directions. In crystal coordinates these axes form the columns of
\begin{equation}
 R=\begin{pmatrix}
 -0.70710678& 0.70697581& 0.01360894\\
 -0.70710678&-0.70697581&-0.01360894\\
  0&-0.01924595&0.99981478
 \end{pmatrix}.
\end{equation}

For partner $\nu$ of doublet $s$ and spin $\alpha$, let $\Psi_{s\nu\alpha}$ contain the three orbital components of the isolated hole. The averaged vector $f_{s\nu\alpha}$ has units \AA$^{-3/2}$. Summing over spin and averaging over partners gives the dimensionless orbital weight matrix $Z_s$,
\begin{equation}
 f_{s\nu\alpha}=R^T\int w_0(r)\Psi_{s\nu\alpha}(\mathbf r)\,\mathrm{d}^3r,
 \qquad Z_s=\frac{\Omega_{66}}{2}\sum_{\nu,\alpha} f_{s\nu\alpha}f_{s\nu\alpha}^\dagger.
\end{equation}
We use the reference volume $\Omega_{66}=(2a)^3=1281.54634$~\AA$^3$, with the lattice constant $a$ of Sec.~\ref{sec:periodic}. Thus $\bm f=\sqrt{\Omega_{66}} f_{s\nu\alpha}$ in main-text Eq.~\textup{(\ref*{M-eq:matching})}. We multiply each 218-atom electronic amplitude by $\sqrt{27/8}$ once to match this convention. Here $27/8$ is the ratio of the numbers of conventional cells in the two supercells. We do not rescale for the 0.7\% difference between the PBE and experimental lattice constants.

The traces of $Z_0$ and $Z_1$ are 0.0464990 and 0.0241809. Dividing by $\Omega_{66}$ gives the squared hole amplitudes at the defect, $3.62835\times10^{-5}$ and $1.88685\times10^{-5}$~\AA$^{-3}$. The odd orbital contributes a fraction $(Z_s)_{11}/\operatorname{tr}Z_s$, equal to 0.0319 and 0.4453 for TX0 and TX1. Here we square the spatially averaged amplitudes. In main-text Fig.~\ref*{M-fig:extent}(d) we integrate the squared amplitudes over each cube.

For periodic states we take the same spatial average by weighting each plane wave by $F(G)$. Each column of the dimensionless matrix $T_c$ contains the local orbital amplitudes of one periodic state. The inverse $T_c^{-1}$ gives the combination of periodic states that matches each isolated amplitude [main-text Eq.~\textup{(\ref*{M-eq:matching})}]. The resulting weights for channel $c$ are
\begin{equation}
 T_c=R^T\left[\sum_{\mathbf G}F(G)X_{\mathbf G}B_0^T\right]R,\qquad
 \rho_{s,c}=T_c^{-1}Z_s(T_c^{-1})^\dagger .
 \label{eq:updatedTransfer}
\end{equation}
We assume the same local electronic response for periodic and isolated holes. Both channels use the same $Z_s$. We choose the negative reference for light ($c=\mathrm R$) and the neutral reference for vibrations ($c=\mathrm{NR}$) from the size tests in Sec.~\ref{sec:updatedSize}.

We retain the absolute normalization of $\rho_{s,c}$. Mirror symmetry separates the odd orbital from the two even orbitals. With $N_s=N_i(L_{is},\eta)$ from Sec.~\ref{sec:revKinetics}, the fraction of nonradiative decay through the odd orbital in main-text Table~\ref*{M-tab:doublets} is $(\rho_{s,\rm NR})_{11}(N_s)_{11}/\operatorname{tr}(\rho_{s,\rm NR}N_s)$.

\emph{Effect of matching.} A collinear calculation supplies three orbital amplitudes. Assigning a lifetime to either doublet also requires its spin and orbital composition. To isolate the effect of matching we set both $T_c=I_3$ in Eq.~\eqref{eq:updatedTransfer}, keeping $Z_s$, the rate matrices and population transfer fixed. The H and D total rates are then $9.80\times10^5$ and $2.27\times10^5$~s$^{-1}$. Restoring $T_c$ raises the H rate by 14.7\% and lowers the D rate by 2.3\%.

\subsection{Population transfer between TX0 and TX1}\label{sec:acoustic}
An acoustic phonon of energy $\Delta$ can transfer the hole between doublets. We calculate its strain using Si elastic constants $(C_{11},C_{12},C_{44})=(165.928,64.095,79.365)$~GPa and mass density $\rho_{\rm mass}=2320.04$~kg\,m$^{-3}$.\cite{wortman1965} For each propagation direction $\mathbf n$ we solve the Christoffel equation for the speed $v_\lambda$ and polarization $\mathbf e_\lambda$ of branch $\lambda$. At $q=\Delta/(\hbar v_\lambda)$ the strain pattern is $S=(\mathbf n\mathbf e_\lambda^T+\mathbf e_\lambda\mathbf n^T)/2$.

The strain interaction has diagonal entries $b_v(\operatorname{tr}S-3S_{ii})$ and off-diagonal entries $-\sqrt{3}d_vS_{ij}$, with $(b_v,d_v)=(-2.10,-4.85)$~eV as in Sec.~\ref{sec:revStress}.\cite{bir1974,piot2022} We evaluate its matrix $M_\lambda$ between doublets including the phase $\exp(iq\mathbf n\cdot\mathbf r)$. The spontaneous phonon emission rate from TX1 to TX0 in SI units is
\begin{equation}
 d_0=\sum_\lambda\left\langle
 \frac{q^3\operatorname{tr}(M_\lambda^\dagger M_\lambda)}
 {4\pi\rho_{\rm mass}\hbar v_\lambda^2}
 \right\rangle_{\mathbf n},
\end{equation}
where brackets denote a normalized angular average. At temperature $T$, phonon absorption gives the upward rate $u=d_0/[\exp(\Delta/k_{\rm B}T)-1]$. Stimulated emission raises the downward rate to $d=d_0+u$. At 4.2~K and zero stress $u=7.8830\times10^7$~s$^{-1}$ and $d=3.62738\times10^{11}$~s$^{-1}$.

\subsection{Transfer between cells of 218, 514 and 1002 atoms}\label{sec:updatedSize}
\emph{Choice of periodic reference.} We test which reference best predicts how electronic amplitudes change with cell size. At the ground-state geometry we compare VASP PBE transition currents between determinants (including projector augmented-wave corrections) and linear electron--phonon couplings for H and both carbons. For $8n^3+2$ atoms we multiply each amplitude matrix by the square root of the cell volume to obtain $Y_n$. We evaluate the periodic matrices $T_n$ at $a=5.469$~\AA\ and $|\mathbf m|\le5n$ with the HSE06 interactions fixed.

If only the hole amplitudes change, $B=T_3^{-1}T_4$ maps the 218-atom amplitudes to the 514-atom cell. To allow for different orbital bases we minimize the relative mismatch over unitary matrices $V_3,V_4$ using the Frobenius norm,
\begin{equation}
 r=\min_{V_3,V_4}\frac{\|Y_3 V_3 B-Y_4 V_4\|_F}{\|Y_4\|_F}.
\end{equation}
\begin{center}
\begin{tabular}{lrr}
\hline
Periodic reference & Transition current mismatch (\%) & Coupling mismatch (\%)\\ \hline
Neutral  & 7.42--9.06 & 5.08--5.09\\
Negatively charged & 2.53--2.67 & 9.20--9.25\\ \hline
\end{tabular}
\\[3pt]{\small Alt text: The negatively charged reference gives a smaller transition current mismatch, while the neutral reference gives a smaller coupling mismatch.}
\end{center}
Singular values and row norms bound $r$ from below. For the upper bounds we align singular vectors and phases and take the best of six permutations. The negative reference gives the smaller mismatch for light and the neutral reference for vibrations. Even with the neutral reference, the coupling for H displacement along the C--H bond differs by 42\%.

\emph{Independent test at 514 and 1002 atoms.} We extend the Si lattice at $a=5.469$~\AA\ with the relaxed defect core fixed. We use collinear PBE in RESCU at $\Gamma$ with a TM double-$\zeta$ polarized basis and target grid spacing 0.30~bohr. From the neutral ground-state geometry we displace H and C$_{\rm W}$ separately along the C--H bond and C$_{\rm S}$ along $[1\bar{1}0]$ by $\pm0.030$~\AA. Using the inverse overlap matrix, we align the three displaced spin-down valence states with the reference states. For each state $v$ we multiply the central difference of its overlap with the original first empty orbital $b$ by $\epsilon_v-\epsilon_b$.

The sum of squared couplings for these motions, multiplied by cell volume, falls by 24\%. Changing only the hole allows at most a 7.4\% decrease. We obtain this bound from the smallest generalized eigenvalue of $(T_5 T_5^T,T_4 T_4^T)$ for the neutral periodic matrices at a cutoff of $2.6$~\AA$^{-1}$. The local one-electron PBE couplings therefore still depend on cell size. The corresponding change in the many-electron HSE06 rates remains undetermined.

\section{From electronic transitions to a lifetime}\label{sec:updatedRates}

When the localized electron fills the hole, it can emit a photon or transfer all the energy to vibrations. We calculate both transition amplitudes for each of three hole orbitals. We sum over final vibrations (Sec.~\ref{sec:updatedVib}) and apply the orbital weights (Sec.~\ref{sec:updatedHole}) to obtain both decay rates for each doublet.

\subsection{Electronic states and linear coupling}\label{sec:revElectronic}

\emph{Reference geometry.}
To isolate the electronic response, we evaluate T$^0$ and TX at the same geometry, the PBE ground-state structure of the unstrained 218-atom cell. We use the vertical excitation energy $V=0.96450317$~eV from VASP HSE06 to convert orbital changes to transition amplitudes. The energy available for decay comes from the separately relaxed structures in Eq.~\eqref{eq:updatedL}.

\emph{Three hole configurations.}
At $\Gamma$ we occupy 435 spin-up and 434 spin-down orbitals. We promote a spin-down electron from band 434 to the defect orbital $\app$ (band 435). With the same excited-state orbitals we also place the hole in band 432 or 433. Let $G$ be the ground-state Slater determinant and $\mathcal E$ the matrix of three excited determinants. We remove their projections $Go$ onto $G$, with $o=G^\dagger\mathcal E$, and orthonormalize the columns,
\begin{equation}
 R_\perp=(\mathcal E^\dagger\mathcal E-o^\dagger o)^{-1/2},\qquad
 \mathcal E_\perp=(\mathcal E-Go)R_\perp .
\end{equation}
We take the positive inverse square root. To put the holes in a common basis, we conjugate the valence overlap matrix to account for the missing electron and rotate by its unitary polar factor.

\emph{Linear couplings for H and both carbons.}
We recompute $G$ at displacements of $\pm0.030$~\AA\ along each Cartesian coordinate $\alpha$ of H and both carbons. For each spin we project the displaced occupied orbitals onto the reference occupied and empty orbitals within 482 bands, obtaining $S_{oo}$ and $S_{vo}$. The product $S_{vo}S_{oo}^{-1}$ cancels arbitrary rotations among the displaced occupied orbitals. Its central difference gives the coefficients for replacing one occupied orbital by an empty one in the derivative $\partial_\alpha G$. We choose the phase so that $G^\dagger\partial_\alpha G=0$.

Projecting this derivative onto excited configuration $j$ gives the linear coupling
\[
 D_{\alpha j}=-V\langle\partial_\alpha G|\mathcal E_{\perp j}\rangle .
\]
For each spin we multiply the overlap cofactors by the determinant overlap of the other spin. To express $D$ in the 66-atom normalization of Sec.~\ref{sec:revTransfer}, we multiply by $\sqrt{27/8}$. We choose the common phase so the inner product with the six reference carbon rows is real and positive.

\subsection{Nonlinear electron--phonon coupling}\label{sec:nonlinear}

Stretching or bending the bond changes the coupling coefficients. We use the many-electron derivatives of Sec.~\ref{sec:revElectronic} at the reference geometry and estimate the changes from one-electron orbital overlaps.

In main-text Eq.~\textup{(\ref*{M-eq:field})}, $\bm q$ gives Cartesian displacements from this geometry in \AA. We project the displacement of H relative to C$_{\rm W}$ onto the stretch and two bend axes to obtain $\bm b=(s,u,v)$. The vector $\bm r$ gives the displacement of H alone along the same axes. All isotopes share the four terms in the equation and the size factor $c_j$ applied below.

\emph{Linear term $\widetilde D$.}
We start with VASP PBE coupling coefficients for H, both carbons and 17 neighboring Si atoms in the 218-atom cell. We match signs on the carbon rows and multiply by $\sqrt{27/8}$. The 66-atom HSE06 calculation supplies the remaining coefficients. For the harmonic projection we use the shared sites and set entries outside the 51-site region to zero in the crystal center-of-mass frame. In both local and harmonic spaces we replace the nine H and carbon rows $\mathcal C$ by $D$. This changes only the first term of main-text Eq.~\textup{(\ref*{M-eq:field})}.

\emph{One-electron estimates at displaced geometries.}
At geometry $\bm R$ we fix valence orbital $j$ and recompute $\app$ after steps $\pm h$ along direction $\bm e$. We multiply the central difference of their overlap $O_j$ by the orbital energy separation at $\bm R$,
\begin{equation}
 g_{j,\bm e}(\bm R) =
 (\epsilon_{\app}-\epsilon_j)
 \frac{O_j(+h)-O_j(-h)}{2h},\qquad
 O_j(h)=\langle\psi_j(\bm R)|\psi_{\app}(\bm R+h\bm e)\rangle .
 \label{eq:orbitalSlope}
\end{equation}
The relative signs of these couplings determine how the amplitudes interfere. We choose the phase of each displaced defect orbital to give positive overlap with its reference. Between geometries we track the phase of $\app$ and align the three valence orbitals by the unitary polar factor of their overlap.

In the 66-atom cell we use RESCU HSE06 at 20 H positions on the bond axis and 19 off axis. At each position we displace H by $\pm0.020$~\AA\ along the stretch and each bend. At zero displacement we compare the H gradient $\bm d_j$ with a separate Cartesian HSE06 result $\bm d_j^{\rm cart}$ in the same cell. Expressing both in common axes, we scale the derivatives by $\bm d_j\cdot\bm d_j^{\rm cart}/|\bm d_j|^2$, giving factors of 0.99506, 1.00524 and 1.07564.

In the 218-atom cell we shorten the bond by 0.15~\AA\ or extend it by 0.15, 0.30 or 0.45~\AA. At each length we use VASP PBE to displace H, both carbons and 17 Si atoms separately by $\pm0.010$~\AA\ along each Cartesian axis. We include the projector augmented-wave (PAW) contribution to the overlaps.

\emph{Nonlinear bond response $B_j$.}
Using a Gaussian kernel with mirror symmetry, we fit the derivatives of a smooth function to the 39 sets of H derivatives. Subtracting its value and linear term at zero leaves the nonlinear response. We then compare how the H gradients change along the bond axis in the 218- and 66-atom cells. We fit their difference to $\sum_{k=1}^3s^k\bm b_{kj}$. To reproduce this gradient difference we add to $B_j$ the term
\begin{equation}
 \sum_{k=1}^3s^k\left[\bm b_{kj}\cdot\bm b-
                    \frac{k}{k+1}s b_{kj,s}\right].
\end{equation}
Here $b_{kj,s}$ is the stretch component of $\bm b_{kj}$. The correction includes mixed powers such as $s^3v$. For $\bm b=\bm b_{\rm loc}+\bm b_{\rm lat}$ we retain the full local response and first order in lattice motion, $B_j(\bm b_{\rm loc})+\bm b_{\rm lat}\cdot\nabla B_j(\bm b_{\rm loc})$.

\emph{Coupling to neighboring atoms.}
The coordinates $\xi_\nu$ describe relative carbon motion and combinations of Si displacements related by mirror symmetry. From the four stretches in the 218-atom cell we fit changes $C_{\nu j}$ in their coupling coefficients to $s,s^2,s^3$. A change linear in $s$ thus contributes a term proportional to $s\xi_\nu$. For H and C$_{\rm W}$ moving together at fixed separation we add their gradients.

\emph{Response $P_j$ of H alone.}
To resolve angular variations in the H gradient field $\bm F_j$, we drop five axial positions with $s>0.54$~\AA\ from the 66-atom scan and add six with both bends displaced. We fit $\bm F_j$ at these 40 geometries. We then seek a polynomial $p_j$ whose gradient approximates $\bm F_j$ where the emitting H wavefunction has appreciable weight. With nuclear probability density $\rho$ and polynomial test functions $f$, we solve
\begin{equation}
 \langle\nabla f,\nabla p_j\rangle_\rho=\langle\nabla f,\bm F_j\rangle_\rho,
 \qquad p_j(0)=0 .
\end{equation}
We use Gaussian moments through degree 14 and anharmonic corrections through degree eight. After subtracting the radial integral of the original field, we retain in $P_j$ the terms with at least two transverse powers.

The bond and angular fits use Gaussian kernel lengths $(0.8,0.8,1.2)$ and $(0.8,1.2,1.2)$~\AA, respectively. In the angular fit we multiply off-diagonal derivative covariances by 0.999. In each fit we add $\lambda^2/\overline{\ell^2}$ to the diagonal, where $\overline{\ell^2}$ is the mean squared kernel length. We use $\lambda=0.003$ for the bond fit and 0.0003 for the angular fit.

For the odd orbital we also fit eight axial H displacements with HSE06 in the 218-atom cell. With $r_s$ the axial component of $\bm r$ and $z=r_s/(0.30~\text{\AA})$, this adds $(0.588707z+0.066708z^2)$~meV to $P_1$. This term adds 1.962~meV/\AA\ to the linear coupling along the bond even after we replace the nine rows in $\widetilde D$. We form coordinate products before truncating the basis and retain up to four harmonic factors in $P_j$.

\emph{Cell size.}
To estimate how the linear couplings change with cell size, we repeat Eq.~\eqref{eq:orbitalSlope} with VASP PBE in 218- and 514-atom cells at the ground-state geometry. We use $\pm0.010$~\AA\ displacements along all nine directions in $\mathcal C$. For orbital $j$ we multiply the entire right side of main-text Eq.~\textup{(\ref*{M-eq:field})} once by
\[
 c_j=\left[
 \frac{\Omega_{514}\sum_{\alpha\in\mathcal C}|g^{514}_{\alpha j}|^2}
      {\Omega_{218}\sum_{\alpha\in\mathcal C}|g^{218}_{\alpha j}|^2}
 \right]^{1/2}.
\]
The cell volumes $\Omega$ remove the leading normalization of extended orbitals. In order of increasing valence energy we obtain 0.906995, 0.930713 and 0.972647. We assume the same factor for all displacement orders within each orbital, keeping the orbital directions and periodic map fixed. Below, $W_j$ includes $c_j$.

\emph{Sensitivity to scaling.} With the hole matrices fixed, applying $c_j$ only to linear terms gives lifetimes of 0.823 and 4.404~$\mu$s for H and D. Omitting $c_j$ gives 0.804 and 4.374~$\mu$s. The respective H/D nonradiative rate ratios are 20.36 and 20.29, compared with 20.61 for scaling at all orders.

\subsection{From the transition current to a dipole}\label{sec:light}

For the same three configurations we calculate how H motion changes the transition current, then convert it to a dipole for each vibrational transition.

\emph{Current at fixed geometry.}
With plane-wave coefficients $C$ and projector coefficients $B$, the PAW overlap and current along axis $\ell$ are\cite{blochl1994,kresse1999}
\begin{align}
 S&=C^\dagger C+B^\dagger\Delta S B,\\
 J_\ell&=\frac{\hbar^2}{m_e}
 (C^\dagger G_\ell C-iB^\dagger\Delta M_\ell B).
\end{align}
Here $G_\ell$ is the reciprocal-vector component along $\ell$. We obtain $\Delta S$ and $\Delta M_\ell$ by subtracting the smooth overlap and gradient integrals from their all-electron counterparts. For each spin, the occupied overlap matrix $O$ gives the one-body matrix element $\operatorname{tr}[\operatorname{adj}(O)J_\ell]$, where $\operatorname{adj}$ denotes the adjugate. Combining spins and removing the ground-state component (Sec.~\ref{sec:revElectronic}) gives $\mathcal J_\ell=G^\dagger J_\ell(\mathcal E-Go)R_\perp$ in units of energy times length.

\emph{Dependence on H motion.}
We displace H by $\pm0.150$~\AA\ along the bond and $\pm0.030$~\AA\ along each bend. We update the ground orbitals and both sets of PAW projectors, holding the excited pseudo-orbitals fixed. We align the ground-state phase by overlap and the three excited configurations by polar decomposition. For step $h_i$ along axis $i$, let $\mathcal J_i^\pm=\mathcal J(\pm h_i\bm e_i)$ and $\mathcal J_0=\mathcal J(0)$. We retain linear and diagonal quadratic terms in the local bond displacement $\bm b_{\rm loc}$,
\begin{equation}
 \mathcal J(\bm b_{\rm loc})=\mathcal J_0+
 \sum_i\left[
 \frac{\mathcal J_i^+-\mathcal J_i^-}{2h_i}b_{{\rm loc},i}
 +\frac{\mathcal J_i^++\mathcal J_i^--2\mathcal J_0}{2h_i^2}b_{{\rm loc},i}^2
 \right].
\end{equation}

\emph{Transition dipole.}
We measure the vibrational Hamiltonians $h_g$ of T$^0$ and $h_e$ of TX from their respective lowest levels. For ZPL energy $L$, $A=L-h_g$ gives the energy available to the photon. The nuclear kinetic energy cancels in $A+h_e=L+h_e-h_g$, which is therefore the energy difference between the two potential surfaces at each geometry. Dividing the current by this energy difference gives the dipole in length units. Starting in the TX vibrational ground state $|\tau\rangle$, we expand the inverse about the vertical excitation energy $V$ through fourth order,
\begin{equation}
 |d_4\rangle=V^{-1}\sum_{m=0}^4 [1-(A+h_e)/V]^m \mathcal J|\tau\rangle .
\end{equation}
The transition dipole in main-text Eq.~\textup{(\ref*{M-eq:light})} includes the charge $e$. We therefore include $e^2$ in the photon rate below.

\subsection{Rate matrices, lifetime and photon yield}\label{sec:revKinetics}

\emph{Final vibrational states.}
For isotope $i$ the final vibrations absorb energy $\varepsilon_{if}$. In nonradiative decay they take up the full ZPL energy $L$. We approximate the energy-conserving delta function by a Gaussian. In radiative decay a photon carries the remainder. We add amplitudes for all motions reaching the same $f$ before squaring.

The $j$th entry of the row $w_{if}$ is $\langle f|W_j|\tau_i\rangle$, where $|\tau_i\rangle$ is the initial vibrational state. The dipole matrix $\mathcal D_{if}$ contains $\langle f|d_4\rangle$, with rows for polarizations and columns for orbitals. Retaining all three orbitals lets us apply the hole weights after summing over $f$. With $G_\eta$ a unit-area Gaussian of standard deviation $\eta$ and $[x]_+=\max(0,x)$, the $3\times3$ rate matrices are
\begin{align}
 N_i(L,\eta)&=\frac{2\pi}{\hbar}\sum_f w_{if}^\dagger w_{if}G_\eta(L-\varepsilon_{if}),\\
 P_i(L)&=\frac{n_r e^2}{3\pi\epsilon_0\hbar^4c^3}\sum_f[L-\varepsilon_{if}]_+^3\mathcal D_{if}^\dagger \mathcal D_{if}.
 \label{eq:updatedPhoton}
\end{align}
Equation~\eqref{eq:updatedPhoton} uses SI units, the Si refractive index $n_r=3.48$ and the speed of light $c$. For the tabulated rates we evaluate the photon sum as the signed moment $\langle d_4|A^3|d_4\rangle$. This replaces $[L-\varepsilon_{if}]_+^3$ by $(L-\varepsilon_{if})^3$. The small negative contribution from states above $L$ lowers each doublet's radiative rate by at most 149~s$^{-1}$.

\emph{Sum over 645 lattice modes.}
To sum $N_i$ without enumerating harmonic occupations, we form the states $|\phi_a\rangle=W_a|\tau_i\rangle$ for each orbital $a$ and evaluate their correlation function
\[
 \mathcal F_{ab}(z)=\langle\phi_a|\exp[z(h_{gi}-L_i)]|\phi_b\rangle .
\]
Here $a,b$ label orbitals, $h_{gi}$ is the final vibrational Hamiltonian for isotope $i$ and $L_i$ the TX0 ZPL energy. Each local level contributes an exponential times a harmonic overlap. In the final normal coordinates the initial harmonic state is a displaced Gaussian. Its width matrix incorporates changes in mode frequencies and directions. Integration gives the overlap and Gaussian moments supply the displacement factors.

To recover $N_i$ we invert the transform at points $z_j=(6-4\,\mathrm{i}j)$~eV$^{-1}$, $0\le j\le1125$, with spacing $\delta t=4$~eV$^{-1}$ and trapezoidal weights $w_0=1/2$, $w_j=1$ for $j>0$. Taking the Hermitian part $\operatorname{Herm} X=(X+X^\dagger)/2$ gives
\begin{equation}
 N_i(L,\eta)=\frac{2\,\delta t}{\hbar}\operatorname{Herm}
 \sum_{j=0}^{1125} w_j \mathcal F(z_j)\exp[-(L-L_i)z_j+\eta^2 z_j^2/2].
\end{equation}

\emph{Doublet rates.}
For doublet $s=0,1$ we set $L_{is}=L_i+s\Delta$. Applying the orbital weights of Eq.~\eqref{eq:updatedTransfer} gives the radiative rate $p_s$ and nonradiative rate $a_s$ in main-text Table~\ref*{M-tab:doublets},
\[
 p_s=\operatorname{tr}[P_i(L_{is})\rho_{s,\rm R}],\qquad
 a_s=\operatorname{tr}[N_i(L_{is},\eta)\rho_{s,\rm NR}] .
\]

\emph{Lifetime and yield.}
We form the population matrix $K$ in main-text Eq.~\textup{(\ref*{M-eq:populations})} from $k_s=p_s+a_s$ and the upward and downward rates $u,d$ of Sec.~\ref{sec:acoustic}.
The smaller eigenvalue gives $1/\tau$. Its right eigenvector $\bm v$, normalized by $v_0+v_1=1$, gives the doublet fractions during slow decay. With $\bm p=(p_0,p_1)^T$ and $\bm a=(a_0,a_1)^T$, the two contributions are $\kr=\bm p^T\bm v$ and $\knr=\bm a^T\bm v$ (main-text Table~\ref*{M-tab:five}).

The yield includes photons emitted during the initial redistribution. For an exciton prepared in TX0 we set $\bm n(0)=\bm e_0=(1,0)^T$. Integrating the photon flux $\bm p^T\bm n(t)$ over the full decay gives $\Phi_0=\bm p^T K^{-1}\bm e_0$.

\section{Isotope-dependent lifetimes and photon yields}\label{sec:updatedTests}

For each isotope composition, we combine the hole weights (Sec.~\ref{sec:revTransfer}), the population transfer rates (Sec.~\ref{sec:acoustic}) and the radiative and nonradiative rate matrices (Sec.~\ref{sec:revKinetics}). The resulting doublet rates determine the lifetime and photon yield through the population matrix $K$ in main-text Eq.~\textup{(\ref*{M-eq:populations})}.

\subsection{Evaluation of the hydrogen lifetime}\label{sec:updatedExample}

\emph{Full coupling.} For the hydrogen center at 4.2~K, the population-weighted radiative and nonradiative rates are $173\,734$ and $950\,250$~s$^{-1}$, respectively. Their sum gives the inverse lifetime,
\begin{equation}
 \tau_{\rm H}=\frac{1}{(173\,734+950\,250)~\mathrm{s}^{-1}}=0.890~\mu\mathrm{s}.
\end{equation}
Integrating the photon flux over the full decay gives a photon yield of 15.46\%, as reported in main-text Table~\ref*{M-tab:five}.

\emph{Linear coupling.} Retaining only the linear terms in the nonradiative coupling (Sec.~\ref{sec:revAblation}), while keeping the vibrational states, radiative rates and population transfer rates fixed, gives lifetimes of 3.706~$\mu$s for H and 5.404~$\mu$s for D. The corresponding lifetime ratio is 1.46, compared with 5.06 for the full coupling [main-text Fig.~\ref*{M-fig:coupling}(c)].

\subsection{Isotope shifts and zero-phonon emission}\label{sec:toc2}
\begin{table*}[htbp]
\caption{Isotope effects at 4.2~K relative to the hydrogen center with two $^{12}$C atoms. Experimental rates are inverse lifetimes.\cite{kazemi2026} The last column gives the predicted probability of emitting a zero-phonon photon per TX0 excitation.}
\label{tab:updatedLines}
\vspace{2pt}{\raggedright\small Alt text: Deuteration slows decay and increases the zero-phonon photon yield substantially more than carbon-13 substitution.\par}\vspace{2pt}
\begin{ruledtabular}
\begin{tabular}{lrrrrr}
 & \multicolumn{2}{c}{Total rate ($10^3$~s$^{-1}$)} & \multicolumn{2}{c}{Decrease (\%)} & Zero-phonon\\
\cline{2-3}\cline{4-5}
Center & Calculation & Experiment & Calculation & Experiment & yield (\%)\\ \hline
Hydrogen & 1123.98 & 1129.94 & --- & --- & 3.53\\
Deuterium & 222.01 & 208.03 & 80.25 & 81.59 & 18.11\\
$^{13}$C at C$_{\rm S}$ & 1109.12 & 1106.19 & 1.32 & 2.10 & 3.57\\
$^{13}$C at C$_{\rm W}$ & 1084.82 & 1085.78 & 3.48 & 3.91 & 3.66\\
$^{13}$C at both sites & 1074.07 & 1076.43 & 4.44 & 4.74 & 3.69\\
\end{tabular}
\end{ruledtabular}
\end{table*}

To calculate the zero-phonon yield in Table~\ref{tab:updatedLines}, we restrict the photon sum in Eq.~\eqref{eq:updatedPhoton} to the final vibrational ground state but retain all decay channels in $K$. Dividing this yield by $\Phi_0$ gives the fraction of emitted light in the zero-phonon line.

\emph{Basis size and spectral resolution.} Switching from the smaller to the larger basis in Sec.~\ref{sec:evaluator} changes each of the five total rates by less than 0.06\% at $\eta=5$~meV and less than 0.5\% at all four widths tested (2, 3, 4 and 5~meV). Across both bases and all widths, $\tau_{\rm D}/\tau_{\rm H}$ ranges from 4.96 to 5.06. The carbon shifts reverse sign at $n=14$ and $\eta=2$~meV. Substitution at C$_{\rm S}$, C$_{\rm W}$ or both increases the rate by 3.0\%, 2.2\% or 2.3\%, respectively.

\section{Vibrations that absorb the energy}\label{sec:updatedLevels}

\subsection{Identifying a stretch or a bend in a mixed state}\label{sec:toc3}

Because local vibrations mix, we identify levels by how H or D moves relative to C$_{\rm W}$ on the ground electronic surface. For each displacement direction $q$ we select the higher level $j$ with the largest energy-weighted transition strength $(E_j-E_i)|\langle j|q|i\rangle|^2$ from level $i$.

Starting from the vibrational ground state, two steps along the bond identify the stretch overtone. From the overtone, a step along either bend identifies a combination level and a step along the bond identifies the third stretch excitation. These steps assign the symbols in main-text Fig.~\ref*{M-fig:levels}. Recombination reaches each final state in a single transition.

\subsection{Phonons emitted with each local excitation}\label{sec:revLevels}
For doublet $s$ and local level $j$, we sum the nonradiative rate over all occupations of the 645 harmonic modes to obtain $a_{sj}$. Weighting by the slow-decay populations $\bm v$ from main-text Eq.~\textup{(\ref*{M-eq:populations})} gives the contribution $v_0a_{0j}+v_1a_{1j}$ plotted in main-text Fig.~\ref*{M-fig:levels}.

We follow the same transitions to identify the overtone and its two bend combinations in H and D. Together they contribute $425\,265$~s$^{-1}$ in H and only $662$~s$^{-1}$ in D. Dividing the difference of $424\,603$~s$^{-1}$ by the full decrease of $904\,153$~s$^{-1}$ gives the 47\% reported in the article.

\emph{Mean phonon count.} Different phonon occupations can accompany the same local level. In the correlation function of Sec.~\ref{sec:revKinetics} we weight each occupation $n_\nu$ by $\exp(\chi n_\nu)$. Multiplying the weights puts the total count $\sum_\nu n_\nu$ in the exponent. The logarithmic derivative of the level contribution at $\chi=0$ gives the mean count in main-text Fig.~\ref*{M-fig:levels}(c). We hold $\bm v$ fixed and use a centered five-point derivative with step 0.002.

To find the energy in each frequency group of main-text Fig.~\ref*{M-fig:motion}(g), we weight only that group and replace $n_\nu$ by $n_\nu\hbar\omega_\nu/(50~\mathrm{meV})$. Multiplying the derivative by 50~meV gives 18.0, 32.2 and 194.4~meV for the H overtone in order of increasing frequency.

\subsection{Contributions of nonlinear coupling and carbon motion}\label{sec:revAblation}
For each final state $f$ we separate the terms of main-text Eq.~\textup{(\ref*{M-eq:field})} by displacement order. The linear amplitude $\ell_f$ includes the term $\bm q^T\widetilde D_j$ and the first-degree term of $P_j$ (Sec.~\ref{sec:nonlinear}). The nonlinear amplitude $h_f$ includes the bond response $B_j$, the mixed terms $\sum_\nu \xi_\nu C_{\nu j}$ and higher powers in $P_j$. Table~\ref{tab:revAblation} gives the rates from $|\ell_f|^2$, $|h_f|^2$ and their interference $2\operatorname{Re}(\ell_f^* h_f)$ summed over the same final states.

Linear coupling alone gives TX1 nonradiative rates of $303\,199$ and $30\,273$~s$^{-1}$ in H and D. We combine these with the TX0 rates in the first row of Table~\ref{tab:revAblation} to recompute the populations at fixed radiative and population transfer rates.

\begin{table*}[t]
\caption{Contributions to the TX0 nonradiative rate in $10^3$~s$^{-1}$ at 4.2~K. The vibrational states, hole and ZPL energies are identical for all three terms. The sum uses unrounded values.}
\label{tab:revAblation}
\vspace{2pt}{\raggedright\small Alt text: Higher-order coupling dominates nonradiative decay in both isotopes. Deuteration reduces the total nonradiative rate by approximately twentyfold.\par}\vspace{2pt}
\begin{ruledtabular}
\begin{tabular}{lrr}
Contribution & Hydrogen & Deuterium\\ \hline
Linear amplitude squared & 96.026 & 9.120\\
Higher-order amplitude squared & 678.811 & 34.925\\
Interference & 175.041 & 2.028\\
Total & 949.879 & 46.073\\
\end{tabular}
\end{ruledtabular}
\end{table*}

To isolate carbon motion in main-text Fig.~\ref*{M-fig:coupling}(b), we confine all three carbon coordinates to their lowest product state on each surface and solve both projected Hamiltonians at fixed ZPL energy. The other two comparisons retain all states and omit either $P_j$ alone or $B_j$ and $\sum_\nu \xi_\nu C_{\nu j}$ together.

\section{Stress, temperature and photon collection}\label{sec:revStress}

We use the same population equations throughout. Stress changes the hole states and both decay channels. Temperature redistributes the exciton population between TX0 and TX1. A resonant cavity enhances emission into one polarization.

\subsection{Response of the bound hole to uniaxial stress}\label{sec:toc4}

\emph{Strain.}
Uniaxial stress $\sigma$ along the unit vector $\mathbf n$ gives $\sigma_{ij}=\sigma n_i n_j$, with compression negative. The Si compliances $(S_{11},S_{12},S_{44})=(7.68,-2.14,12.6)$~TPa$^{-1}$\cite{wortman1965} give the strain
\[
 \varepsilon_{ii}=(S_{11}-S_{12})\sigma_{ii}+S_{12}\operatorname{tr}\sigma,\qquad
 \varepsilon_{ij}=S_{44}\sigma_{ij}/2\quad(i\ne j).
\]

\emph{Hole states.}
We add the strain interaction $D\otimes I_2$ to the isolated six-band Hamiltonian. The deformation potentials of Sec.~\ref{sec:acoustic} give $D_{ii}=b_v(\operatorname{tr}\varepsilon-3\varepsilon_{ii})$ and $D_{ij}=-\sqrt{3}d_v\varepsilon_{ij}$ for $i\ne j$. At each stress we recalculate the doublets, splitting $\Delta$, orbital weights $Z_s$ and population transfer rates. We hold the TX0 ZPL energy $L_i$, periodic matrices $T_c$, electronic couplings and vibrational potentials fixed. The TX1 rates use the new energy $L_i+\Delta$.

We vary stress along [110], $\onebar$ and [001] from $-0.20$ to $+0.20$~GPa in 0.05~GPa steps. For [110] at 4.2~K we list the splitting $\Delta$, odd orbital contribution to the squared TX0 hole amplitude, rates in $10^3$~s$^{-1}$ and lifetime in $\mu$s.
\begin{center}
\begin{tabular}{rrrrrrrrr}
\hline
 & & & \multicolumn{3}{c}{Hydrogen} & \multicolumn{3}{c}{Deuterium}\\
$\sigma$ (GPa) & $\Delta$ (meV) & Odd (\%) & $\kr$ & $\knr$ & $\tau$ & $\kr$ & $\knr$ & $\tau$\\ \hline
$-0.2$ & 4.297 & 49.32 & 211.4 & 3501.8 & 0.269 & 213.7 & 210.1 & 2.360\\
0      & 3.053 &  3.19 & 173.7 &  950.3 & 0.890 & 175.9 &  46.1 & 4.504\\
$+0.2$ & 7.186 &  0.40 & 140.4 &  635.3 & 1.289 & 142.2 &  28.2 & 5.868\\ \hline
\end{tabular}
\\[3pt]{\small Alt text: For both isotopes, tension along [110] lengthens the excited-state lifetime, while compression shortens it.}
\end{center}
\subsection{Thermal population of the upper doublet}\label{sec:toc5}
At each temperature we update $u$ and $d$ in main-text Eq.~\textup{(\ref*{M-eq:populations})} using the acoustic phonon occupations of Sec.~\ref{sec:acoustic}. We hold $k_0$ and $k_1$ fixed within each scan. The solid curves in main-text Fig.~\ref*{M-fig:hole}(c) use the calculated splitting $\Delta=3.05255$~meV.

For the dashed curves we use the measured $\Delta=1.76$~meV,\cite{bergeron2020} keeping the wavefunctions and TX0 ZPL energy fixed. We reevaluate $P_i$ and $N_i$ for TX1 at $L_i+\Delta$ and recalculate the phonon wave numbers and matrix elements (Sec.~\ref{sec:acoustic}). The spontaneous downward rate $d_0$ falls from $3.627\times10^{11}$ to $1.907\times10^{11}$~s$^{-1}$. We normalize each curve to its 4.2~K lifetime. For H and D these are 0.890 and 4.504~$\mu$s with the calculated splitting and 0.880 and 4.494~$\mu$s with the measured splitting.

\subsection{Photons in a selected cavity mode}\label{sec:revCavity}

We consider a cavity resonant with the TX0 zero-phonon line. To obtain the rate $p_{0z,\mathbf e}$ for polarization $\mathbf e$, we retain only TX0 and the final vibrational ground state in Eq.~\eqref{eq:updatedPhoton} and replace $\mathcal D_{if}$ by $\mathbf e^T\mathcal D_{if}$. Without a cavity, the probability of emitting this photon per TX0 excitation is $z=p_{0z,\mathbf e}\bm e_0^TK^{-1}\bm e_0$.

In weak coupling, enhancement $F$ adds $F p_{0z,\mathbf e}$ to the TX0 decay rate. We increase the first diagonal entry of $K$ by this amount and integrate the photon flux into the added mode. The emission probability $P_{\rm cav}$ and the enhancement required to reach 50\% are
\begin{equation}
 P_{\rm cav}=\frac{Fz}{1+Fz},\qquad F_{1/2}=\frac{1}{z}.
\end{equation}
Table~\ref{tab:revDevice} assumes spatial and spectral overlap and gives the required enhancement before extraction losses.

\begin{table*}[htbp]
\caption{Effect of stress on the center in main-text Fig.~\ref*{M-fig:system}(a) at 4.2~K. The lifetime and total photon yield per TX0 excitation refer to the center without a cavity. $F_{1/2}$ is the added enhancement needed to direct half the excitations into a [110]-polarized cavity mode. We hold the calculated TX0 ZPL energy fixed.}
\label{tab:revDevice}
\vspace{2pt}{\raggedright\small Alt text: Tension along [110] increases the photon yield and reduces the required cavity enhancement for both isotopes.\par}\vspace{2pt}
\begin{ruledtabular}
\begin{tabular}{lrrrrrrr}
 & &\multicolumn{2}{c}{Lifetime ($\mu$s)} & \multicolumn{2}{c}{Yield (\%)} & \multicolumn{2}{c}{$F_{1/2}$}\\
\cline{3-4}\cline{5-6}\cline{7-8}
Axis & Stress (GPa) & Hydrogen & Deuterium & Hydrogen & Deuterium & Hydrogen & Deuterium\\\hline
{}[110] & $-0.2$ & 0.269 & 2.360 & 5.7 & 50.4 & 297.1 & 33.5\\
{}None & 0 & 0.890 & 4.504 & 15.5 & 79.2 & 31.2 & 6.1\\
{}[110] & $+0.2$ & 1.289 & 5.868 & 18.1 & 83.5 & 24.4 & 5.3\\
{}$\onebar$ & $-0.2$ & 1.445 & 10.549 & 8.6 & 63.3 & 58.6 & 7.9\\
{}$\onebar$ & $+0.2$ & 0.492 & 3.161 & 10.6 & 68.6 & 58.4 & 9.0\\
{}[001] & $-0.2$ & 0.851 & 4.126 & 16.5 & 80.8 & 29.2 & 5.9\\
{}[001] & $+0.2$ & 0.496 & 4.928 & 4.2 & 41.9 & 1580.1 & 156.5\\
\end{tabular}
\end{ruledtabular}
\end{table*}

\bibliography{refs}